\documentclass[a4paper,allowtoday,onecolumn,unpublished]{quantumarticle} %Class style
\pdfoutput=1 %This ensures that the output file is a PDF (and not DVI) by setting a flag for pdflatex

\usepackage{dsfont} %Package which allows double stroke symbols, used to write identity \id
\usepackage{microtype} %Greatly improves microtype (text justification)
\usepackage[numbers,sort&compress]{natbib} %Natbib is important for organising references
\usepackage[utf8]{inputenc} %Input what you want e.g., é, Ł, a, ü
\usepackage[T1]{fontenc} %Output what you want e.g., é, Ł, a, ü
\usepackage[british]{babel} %Do hyphenation according to British English
\usepackage[dvipsnames,x11names]{xcolor} %Add more colours (e.g., dark green)
\usepackage[normalem]{ulem} %Strikeout for MTQ's removals
\usepackage{amsmath,amssymb,amsthm,bm,amsfonts,bbm,stmaryrd} %Useful math packages without mathtools (to avoid conflict)
\usepackage{mathtools} %Useful math package
\usepackage{physics} %Useful physics/math package (It has a nice Dirac notation and Tr macros, be careful not to have conflicts)
\usepackage{multirow}
\usepackage[colorlinks=true,citecolor=green,linkcolor=Purple,urlcolor=Magenta]{hyperref} %Hyperlinks with nice colours
\usepackage[capitalize,nameinlink]{cleveref}
\usepackage{tikz}
\usepackage[scaled=0.8]{FiraMono}
\usepackage{colortbl}
\usepackage{subfig}
\usetikzlibrary{positioning,arrows.meta}
\renewcommand{\geq}{\geqslant}

\renewcommand{\leq}{\leqslant}
\newcommand{\cc}{\cellcolor[gray]{0.9}}

\newcommand{\1}{\mbox{1}\hspace{-0.25em}\mbox{l}}
\newcommand{\id}{\mathds{1}}

\makeatletter 
\newcommand{\doublewidetilde}[1]{{%
  \mathpalette\double@widetilde{#1}%
}}
\newcommand{\double@widetilde}[2]{%
  \sbox\z@{$\m@th#1\widetilde{#2}$}%
  \ht\z@=.9\ht\z@
  \widetilde{\box\z@}%
}
\makeatother
\newcommand*{\Eprint}[2]{\href{#1}{#2}\ignorespaces}
\newtheorem{definition}{Definition}

\newcommand{\KGThreeNumerator}{42737280648253599366956331764420469419302335302012289785495352770560000}
\newcommand{\KGThreeDenominator}{29534154257359273183766196991579811612780734251577127564395922914599751}
\newcommand{\KGThreeBound}{\frac{\KGThreeNumerator}{\KGThreeDenominator}}
\newcommand{\KGFourBound}{\frac{598552175055752974731019246672284305455384449166859573545645637632000000}{390188997591731439051544113113974463856703485288898895564794883240697053}}

\begin{document}
\title{Capibara.jl: A user-friendly Julia package\newline for two-qubit steering and Bell nonlocality}

\author{Lucas E. A. Porto}
\address{Sorbonne Université, CNRS, LIP6, F-75005 Paris, France}
\orcid{0000-0001-9509-5951}
\author{Sébastien Designolle}
\address{Inria, ENS de Lyon, UCBL, LIP, 69342, Lyon Cedex 07, France}
\orcid{0000-0003-0303-3556}
\author{Marco Túlio Quintino}
\address{Sorbonne Université, CNRS, LIP6, F-75005 Paris, France}
\address{JFLI, CNRS, National Institute of Informatics, University of Tokyo, Tokyo, Japan}
\orcid{0000-0003-1332-3477}
\date{17th December 2026}

\begin{abstract}
Entanglement, steering, and Bell nonlocality are distinct forms of quantum correlations that underpin our current understanding of quantum theory.
A central problem is to characterise and identify the quantum states capable of exhibiting these correlations, which is in general a very difficult task.
Even for the simplest case of two qubits, while entanglement is easily characterised by partial transposition, deciding whether a given two-qubit state can manifest Bell nonlocality or steering is considerably more challenging.
In this work, we gather, refine, and implement in a user-friendly way computational methods that either certify the existence of local hidden-state (LHS) and local hidden-variable (LHV) models or demonstrate violations of steering and Bell inequalities for two-qubit states under projective measurements.
Our code is openly available as a \texttt{Julia} package named \href{https://lucporto.github.io/Capibara.jl/dev/}{\texttt{Capibara.jl}}.
%(Completely Automated Programme to Investigate Bell And Related Aspects)
We apply these methods to estimate, with respect to the Hilbert-Schmidt measure, the relative volumes of two-qubit states that are unsteerable, one-way steerable, and Bell local, values we contrast with the volume of separable qubit pairs.
Moreover, we obtain LHV models for partially entangled two-qubit states subjected to different noise models.
In particular, we construct an exact LHV model for all projective measurements on the two-qubit Werner state with visibility $\eta \approx 0.69106$.
This model additionally certifies an analytical upper bound on the Grothendieck constant of order three, $K_G(3) < 1.44705$.
\end{abstract}

\maketitle
\tableofcontents

\section{Introduction}
The correlations that quantum systems demonstrate are among the most disruptive aspects of quantum theory.
Although many quantum phenomena exhibit nonclassical features, it is arguably in the correlations between spatially separated observers that quantum theory departs most radically from classical theories~\cite{Peres2002Book}.
Moreover, quantum correlations, specifically in the form of entanglement~\cite{Horodecki2009Review}, steering~\cite{Uola2020ReviewSteering}, and Bell nonlocality~\cite{Brunner2014Review}, have been shown to be useful for relevant information processing tasks, such as cryptographic key distribution and randomness generation protocols~\cite{Shor2000SimpleSecurityProof, Branciard2012QKD,Law2014Randomness, Ekert1991QKD, Acin2007QKD, Colbeck2011Random}.

Even though intimately related, in general, entanglement, steering, and Bell nonlocality are inequivalent concepts.
On the one hand, for a quantum state to demonstrate steering, it is necessary that it is entangled, and a state that manifests Bell nonlocality is always capable of demonstrating steering~\cite{Wiseman2007Steering}.
On the other hand, there are entangled states which never lead to steering, and steerable states which never lead to nonlocality~\cite{Werner1989LocalModel, Augusiak2014Review, Quintino2015Inequivalence}.
In other words, entanglement is necessary but not sufficient for steering, and steering is necessary but not sufficient for Bell nonlocality.

In this sense, a natural question is that of understanding and characterising which quantum states are able to exhibit each of these correlations.
For the case of entanglement, while the problem of deciding the separability of an arbitrary state is generally difficult~\cite{Gurvits2003EntIsNP, Gharibian2008EntIsNP, Doherty2004DPSHierarchy}, for small dimensions it becomes much simpler.
In particular, the positive partial transpose (PPT) criterion provides a necessary and sufficient condition for the separability of two-qubit and qubit-qutrit states~\cite{Peres1996PPT, Horodecki1996PPT}.

For steering and Bell nonlocality the problem is complicated even in small dimensions.
To prove that a state cannot exhibit these forms of correlations, one has to construct a so-called local hidden-state (LHS) or a local hidden-variable (LHV) model for any statistics that can be produced with such a state.
Although the first model of this kind dates back to the work of Werner~\cite{Werner1989LocalModel, Wiseman2007Steering}, it was not until the last decade that systematic methods to construct local models for arbitrary entangled states were proposed~\cite{Cavalcanti2016GeneralMethod, Hirsch2016AlgorithmicConstruction, Hirsch2017BetterModels, Designolle2023Grothendieck, Nguyen2019LHSCriterion, Aguilar2024Broadcast, Porto2026LP}.
In general, these methods translate the problem of constructing LHS and LHV models into linear or semidefinite programmes that can be solved efficiently with a computer~\cite{Skrzypczyk2023BookSDP}.
While such methods are in principle applicable to states of arbitrary dimension, in practice they are essentially restricted to lower dimensionalities.

In this work, we gather, refine, and implement in an easy-to-use way computational methods to study steering and Bell nonlocality of two-qubit states under projective measurements.
Our code is developed in \texttt{Julia}, and it is openly available as the package \href{https://lucporto.github.io/Capibara.jl/dev/}{\texttt{Capibara.jl}}.
We then use these methods to estimate the volumes, according to the Hilbert-Schmidt measure, of two-qubit states that admit LHS and LHV models.
We also consider restricted classes of LHS and LHV models, with respect to scenarios where only a finite number of measurements can be applied to the state~\cite{Terhal2003SymQuasiExt, bavaresco17}.
These volumes can be compared with the volume of separable two-qubit states, which has recently been analytically computed~\cite{Huong2024SepVolume}.
Additionally, we obtain LHV models for partially entangled two-qubit states under local and global depolarising noise.
We construct, in particular, an exact LHV model for the two-qubit Werner state under projective measurements~\cite{Werner1989LocalModel, Hirsch2017BetterModels, Designolle2023Grothendieck}, which translates into a certified analytical upper bound for the Grothendieck constant of order three $K_G(3)$~\cite{Grothendieck1956Constants, Acin2006Grothendieck, Krivine1979Grothendieck, Hirsch2017BetterModels, Designolle2023Grothendieck}.

\section{Entanglement, steering, and Bell nonlocality}
Let us start by fixing notation and presenting some of the basic definitions.
Throughout this work, the set of $d$-dimensional quantum states, i.e., the set of positive semidefinite linear operators on the complex Euclidean space $\mathbb{C}^d$ with unit trace, is denoted by $\mathcal{D}(\mathbb{C}^d)$.
In this sense, a state $\rho_{AB}$ of a quantum system of two parties, Alice and Bob, is an element of $\mathcal{D}(\mathbb{C}^{d_A} \otimes \mathbb{C}^{d_B})$, where $d_A$ and $d_B$ are the dimensions of the local subsystems of Alice and Bob, respectively.
The methods we discuss in this work aim at characterising the correlations between Alice and Bob when they share any given (two-qubit, i.e., $d_A = d_B = 2$) state $\rho_{AB}$.
More precisely, we aim at understanding when the correlations between Alice and Bob can or cannot be explained in classical terms when they share the state $\rho_{AB}$.

The first natural notion in this direction is associated with whether the correlations between the reduced states of Alice and Bob can be explained by classical means, which leads to the definition of \textit{entanglement}~\cite{Werner1989LocalModel, Horodecki2009Review}.
\begin{definition}[Entanglement]
    A bipartite quantum state $\rho_{AB} \in \mathcal{D}(\mathbb{C}^{d_A} \otimes \mathbb{C}^{d_B})$ is \textit{separable} if there exists a set $\Lambda$; a probability density $\pi$ over this set; and, for each $\lambda \in \Lambda$, quantum states $\rho_A^\lambda \in \mathcal{D}(\mathbb{C}^{d_A})$ and $\rho_B^\lambda \in \mathcal{D}(\mathbb{C}^{d_B})$ such that
    \begin{equation}
        \rho_{AB} = \int_\Lambda \pi(\lambda) \rho_{A}^\lambda \otimes \rho_B^{\lambda} ~\mathrm{d}\lambda.
    \end{equation}
    Otherwise, $\rho_{AB}$ is \textit{entangled}.
\end{definition}
\noindent Entanglement is a key underlying resource for many interesting quantum phenomena, such as quantum dense coding~\cite{Bennett1992DenseCoding} and quantum teleportation~\cite{Bennett1993Teleportation}, and the theory of entanglement, which studies its characterisation, manipulation, and usage, has been thoroughly explored in the past decades.
For a review on these developments, we refer the reader to~\cite{Horodecki2009Review}.

Deciding whether an arbitrary quantum state $\rho_{AB} \in \mathcal{D}(\mathbb{C}^{d_A} \otimes \mathbb{C}^{d_B})$ is entangled is in general a difficult problem~\cite{Horodecki2009Review, Gurvits2003EntIsNP, Gharibian2008EntIsNP, Doherty2004DPSHierarchy}, but in the cases where $d_Ad_B \leq 6$, it admits a simple solution.
In these cases, a state $\rho_{AB} \in \mathcal{D}(\mathbb{C}^{d_A} \otimes \mathbb{C}^{d_B})$ is separable if and only if the operator $\rho_{AB}^{T_B}$, where $T_B$ denotes the partial transposition over Bob's subsystem~\cite{Nielsen&Chuang2010Book}, is positive semidefinite~\cite{Peres1996PPT, Horodecki1996PPT}.
This criterion is typically referred to as the \textit{positive partial transpose} (PPT) criterion~\cite{Horodecki2009Review}.

For two-qubit states, i.e., $d_A = d_B = 2$, the PPT criterion can be even further simplified.
Since the partial transpose of a two-qubit density matrix has at most one negative eigenvalue~\cite{Augusiak2008DetSeparability, Sanpera1998QuantumInsep, Verstraete2001EntNegativity}, a two-qubit state $\rho_{AB} \in \mathcal{D}(\mathbb{C}^2 \otimes \mathbb{C}^2)$ is separable if and only if $\det\left(\rho_{AB}^{T_B}\right) \geq 0$.
This means that deciding the separability of two-qubit states is a very simple problem, as it can be solved by performing a partial transposition on the corresponding density matrix, and computing the determinant of the resulting matrix.

Beyond the notion of entanglement, one can consider the correlations not only between the reduced states of Alice and Bob, but also between the statistics of measurements they perform on a shared state $\rho_{AB}$.
This perspective is associated with the concepts of \textit{steering}~\cite{Uola2020ReviewSteering, Wiseman2007Steering} and \textit{Bell nonlocality}~\cite{Brunner2014Review}, which are also central notions to quantum information.
In the first place, steering and Bell nonlocality have a significant value for the foundations of quantum theory, as they underpin some of the most striking and counterintuitive phenomena in quantum physics~\cite{Einstein1935EPR, Wiseman2007Steering, Uola2020ReviewSteering, Brunner2014Review}.
Additionally, they have been proven to be useful resources for several information processing tasks, such as communication complexity problems~\cite{Buhrman2016CCAdvantageImpliesNL, Buhrman2010Review}, quantum cryptography~\cite{Branciard2012QKD, Ekert1991QKD, Acin2007QKD} and randomness generation~\cite{Colbeck2011Random, Law2014Randomness}.

To discuss which states demonstrate steering and Bell nonlocality, we must specify which class of measurements can be performed on them.
In general, a $d$-dimensional measurement in quantum theory is represented by a positive operator-valued measure (POVM), given by a set $\{M_a\}_{a = 1}^k$ of $d$-dimensional positive semidefinite operators $M_a \geq 0$ normalised to the identity, $\sum_{a = 1}^k M_a = \id$~\cite{Nielsen&Chuang2010Book}.
In this work, however, we restrict our analysis to \textit{projective} measurements, for which the measurement elements $M_a$ also satisfy $M_a^2 = M_a$.\footnote{For steering and nonlocality of states under projective measurements, with no loss of generality we can additionally restrict the analysis to rank-one projective measurements, where all the projectors $M_a$ have a single nonzero eigenvalue.}

While in principle this is a restriction of the more general problem, we highlight that, as of today, there is no published example of a two-qubit state which does not exhibit steering or Bell nonlocality for projective measurements, but that does so for more general POVMs~\cite{Nguyen2019LHSCriterion, Zhang2026IncompatibilityPOVM, Zhang2024WernerPOVM, Renner2024WernerPOVM}.
Moreover, if a two-qubit state does not demonstrate steering or nonlocality under projective measurements, it follows that it also does not exhibit these phenomena under any dichotomic POVMs (i.e., POVMs with two outcomes), due to convexity (see, for example,~\cite{Nguyen2019LHSCriterion}).

\begin{definition}[Steering from Alice to Bob]\label{def:unsteerability}
    A bipartite quantum state $\rho_{AB} \in \mathcal{D}(\mathbb{C}^{d_A} \otimes \mathbb{C}^{d_B})$ is unsteerable (from Alice to Bob), or it is said to admit a local hidden state (LHS) model for projective measurements if there exists a set $\Lambda$; a probability density $\pi$ over this set; a state $\rho_B^\lambda \in \mathcal{D}(\mathbb{C}^{d_B})$ for each $\lambda \in \Lambda$; and, for each $\lambda \in \Lambda$ and for each $d_A$-dimensional rank-one projective measurement $\mathbf{M} = \{M_a\}_{a = 1}^{d_A}$, a probability distribution $p_A(a \vert \mathbf{M}, \lambda)$ over $a \in \{1, \ldots, d_A\}$ such that
    \begin{equation}\label{eq:def_lhs}
        \Tr_A(M_a \otimes \id ~\rho_{AB}) = \int_\Lambda \pi(\lambda) p_A(a \vert \mathbf{M}, \lambda) \rho_B^\lambda ~\mathrm{d}\lambda.
    \end{equation}
    Otherwise, the state $\rho_{AB}$ is steerable (from Alice to Bob).
\end{definition}

Note that while the notions of entanglement and Bell nonlocality (see \cref{det:Bell_NL}) are symmetric under the exchange of Alice and Bob, this is not the case for steering.
Analogously to \cref{def:unsteerability}, one can similarly define unsteerability from Bob to Alice, which is not equivalent to the former.
It has been shown that there are states which are steerable from Alice to Bob, but unsteerable from Bob to Alice~\cite{bowles14}.

\begin{definition}[Bell nonlocality]\label{det:Bell_NL}
    A bipartite quantum state $\rho_{AB} \in \mathcal{D}(\mathbb{C}^{d_A} \otimes \mathbb{C}^{d_B})$ is Bell local, or it is said to admit a local hidden variable (LHV) model for projective measurements if there exists a set $\Lambda$; a probability density $\pi$ over this set; and, for each $\lambda \in \Lambda$ and rank-one projective measurements $\mathbf{M}= \{M_a\}_{a = 1}^{d_A}$, $\mathbf{N} = \{N_b\}_{b = 1}^{d_B}$, probability distributions $p_A(a \vert \mathbf{M}, \lambda)$ over $a \in \{1, \ldots, d_A\}$ and $p_B(b \vert \mathbf{N}, \lambda)$ over $b \in \{1, \ldots, d_B\}$ such that
    \begin{equation}
        \Tr(M_a \otimes N_b ~\rho_{AB}) = \int_\Lambda \pi(\lambda) p_A(a \vert \mathbf{M}, \lambda) p_B(b \vert \mathbf{N}, \lambda) ~\mathrm{d}\lambda.
    \end{equation}
    Otherwise, the state $\rho_{AB}$ is nonlocal, that is, it exhibits Bell nonlocality.
\end{definition}

As is the case for entanglement, deciding whether a given state $\rho_{AB} \in \mathcal{D}(\mathbb{C}^{d_A} \otimes \mathbb{C}^{d_B})$ is unsteerable or Bell local is a challenging problem.
Even in low dimensions, however, there is no simple criterion that decides steerability or Bell nonlocality.
The best available tools to deal with these problems are computational methods, proposed and studied in a variety of works in the literature~\cite{Hirsch2016AlgorithmicConstruction, Cavalcanti2016GeneralMethod, Hirsch2017BetterModels, Nguyen2019LHSCriterion, Porto2026LP,Designolle2023Grothendieck, Aguilar2024Broadcast}.
One of the objectives of the present work is precisely to gather and implement refined versions of these methods in an easy-to-use and openly available fashion.

While \cref{def:unsteerability,det:Bell_NL} encompass any correlation statistics that can be produced by applying \textit{all} projective measurements on a given state, a problem of practical relevance is to understand how many measurements the parties need to perform to demonstrate steering or nonlocality using such a state~\cite{Terhal2003SymQuasiExt,bavaresco17}.
We also discuss methods to tackle such problems for any given two-qubit state, primarily based on~\cite{bavaresco17}.
In the definitions below, we use the notation $\{M_{a \vert x}\}$ to indicate a set of $x \in \{1, \ldots, n\}$ measurements, each with $a \in \{1, \ldots, d\}$ outcomes, where $M_{a \vert x}$ denotes the element of measurement $x$ associated with outcome $a$.

\begin{definition}[Steering with $n$ measurements]\label{def:unsteerability_finite}
    A bipartite quantum state $\rho_{AB} \in \mathcal{D}(\mathbb{C}^{d_A} \otimes \mathbb{C}^{d_B})$ is unsteerable (from Alice to Bob) for all sets of $n \in \mathbb{N}$ projective measurements if, for every set of rank-one projective measurements $\{M_{a \vert x}\}$, with $a \in \{1, \ldots, d_A\}$, $x \in \{1, \ldots, n\}$, there exist a finite set $\Lambda$; a probability distribution $\pi$ over this set; a state $\rho_B^\lambda \in \mathcal{D}(\mathbb{C}^{d_B})$ for each $\lambda \in \Lambda$; and, for each $\lambda \in \Lambda$, $x \in \{1, \ldots, n\}$, a probability distribution $p_A(a \vert x, \lambda)$ over $a \in \{1, \ldots, d_A\}$ such that
    \begin{equation}
        \Tr_A(M_{a\vert x} \otimes \id ~\rho_{AB}) = \sum_{\lambda \in \Lambda} \pi(\lambda) p_A(a \vert x, \lambda)\rho_B^\lambda.
    \end{equation}
    \noindent Otherwise, there exists a set of $n$ measurements under which the state $\rho_{AB}$ demonstrates steering.
\end{definition}

\begin{definition}[Bell nonlocality with $n$ measurements]
    A bipartite quantum state $\rho_{AB} \in \mathcal{D}(\mathbb{C}^{d_A} \otimes \mathbb{C}^{d_B})$ is Bell local for all sets of $n \in \mathbb{N}$ projective measurements if, for every pair of sets of rank-one projective measurements $\{M_{a \vert x}\}$ and $\{N_{b\vert y}\}$, with $a \in \{1, \ldots, d_A\}$, $b \in \{1, \ldots, d_B\}$ and $x, y \in \{1, \ldots, n\}$, there exist a finite set $\Lambda$; a probability distribution $\pi$ over this set; and, for each $\lambda \in \Lambda$, $x, y \in \{1, \ldots, n\}$, probability distributions $p_A(a \vert x, \lambda)$ over $a \in \{1, \ldots, d_A\}$ and $p_B(b \vert y, \lambda)$ over $b \in \{1, \ldots, d_B\}$ such that
    \begin{equation}
        \Tr(M_{a\vert x} \otimes N_{b \vert y} ~\rho_{AB}) = \sum_{\lambda \in \Lambda} \pi(\lambda) p_A(a \vert x, \lambda) p_B(b \vert y, \lambda),
    \end{equation}
    \noindent Otherwise, there are sets of $n$ measurements for Alice and Bob that can be used to demonstrate the nonlocality of the state $\rho_{AB}$.
\end{definition}

\begin{figure}
    \centering
    \includegraphics[width=\linewidth]{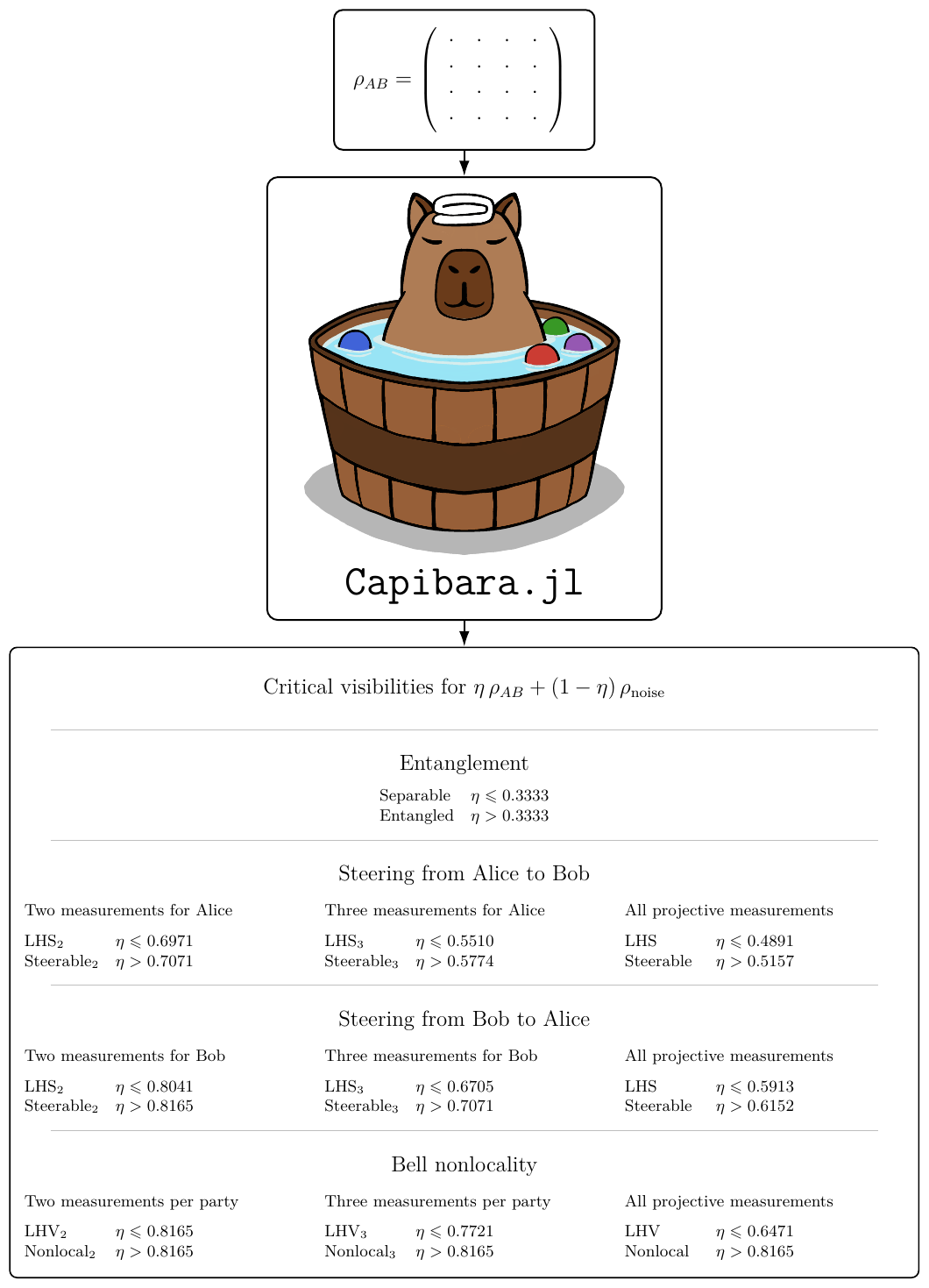}
    \caption{Workflow of the \texttt{Capibara.jl} package.
    The main functions of the package take as an input any two-qubit state and compute its associated critical visibilities of entanglement, steering and nonlocality, with respect to some noise state that can also be chosen by the user.
    The notation $\mathrm{LHS}_2$ is used to denote that the state is unsteerable when the steering party performs any two projective measurements, and similarly for other subscripts.
    The bounds displayed on the figure correspond to $\rho_{AB} = \lvert\phi_{\pi/8}\rangle\langle\phi_{\pi/8}\rvert$, where ${\lvert\phi_{\pi/8}\rangle = \cos(\pi/8)\ket{00} + \sin(\pi/8)\ket{11}}$, and $\rho_{\text{noise}} = \id/2 ~\otimes~ \Tr_A(\rho_{AB})$.}
    \label{fig:capibara}
\end{figure}

\newpage
\section{Contributions}\label{sec:contributions}
\subsection{The \texttt{Capibara.jl} package}
The main goal of the \texttt{Capibara.jl} package is to provide simple-to-use implementations of computational methods for studying steerability and Bell nonlocality of two-qubit states under projective measurements.
In a nutshell, the core functions of the package receive a two-qubit state $\rho_{AB} \in \mathcal{D}(\mathbb{C}^2 \otimes \mathbb{C}^2)$ as an input and compute bounds on its \textit{critical visibilities} of steering and nonlocality under projective measurements, with respect to some noise state.
The critical visibility of steering, for example, is defined as
\begin{equation}\label{eq:critical_visibility}
    \eta_{\mathrm{LHS}}(\rho_{AB}) = \max\{ \eta \in [0,1] ~|~ \eta\rho_{AB} + (1 - \eta) \rho_{\text{noise}} \in \text{LHS}\},
\end{equation}
where $\rho_{\text{noise}} \in \mathcal{D}(\mathbb{C}^2 \otimes \mathbb{C}^2)$ is a fixed two-qubit state, which is assumed to be separable and can, for most methods, be chosen by the user.
The notation $\rho \in \text{LHS}$ is used to denote that $\rho$ admits an LHS model for all projective measurements, according to \cref{def:unsteerability}.
The critical visibilities related to the other definitions presented in the previous sections are defined analogously.

Several methods have been proposed in the literature to compute lower and upper bounds on such visibilities.
In \cref{sec:methods}, we discuss the ones implemented in \texttt{Capibara.jl}.
We have additionally implemented methods to study the optimal score of a given state in steering and Bell inequalities, which are also central concepts in the study of quantum correlations.
For instructions on how to use the available functions, we refer the reader to~\cite{gitCapibara}.
For convenience, the function \texttt{capibara} directly computes many of the associated visibilities using pre-selected methods, so that the user only has to input the desired two-qubit density matrix.

\subsection{The volume of steerable and nonlocal two-qubit states}\label{sec:volumes}
In this section, we use the methods implemented in \texttt{Capibara.jl} to estimate the relative volume, with respect to the Hilbert-Schmidt metric, of the set of two-qubit states that demonstrate steering or nonlocality.
While determining the relative volume of the set of separable two-qubit states is a problem that has been extensively explored in the literature~\cite{Zyczkowski1998VolumeSep, Zyczkowski2003VolumeSep, Slater2007VolumeSep, Slater2012VolumeSep, Slater2013VolumeSep, Lovas2017VolumeSep}, and recently analytically solved~\cite{Huong2024SepVolume}, similar questions for steering and nonlocality have not yet been fully considered.

We have sampled $10^4$ two-qubit states, uniformly distributed in the state space according to the Hilbert-Schmidt metric, and used the methods implemented in \texttt{Capibara.jl} to compute their steering and Bell nonlocality properties.
For some of these states, we could not decide whether they are able to demonstrate steering/nonlocality or not, due to the practical difficulty of achieving convergence with the underlying methods.
In \cref{tab:bounds_all_proj}, \cref{tab:bounds_steering_AB} and \cref{tab:bounds_nonlocality} we exhibit lower and upper bounds on the estimate of the relative volumes of states that admit each of the models.

The computations were divided between a 24-core Intel$^\circledR$ Core™ workstation with 192GB of RAM and an 8-core Intel$^\circledR$ Core™ i5-10400H laptop with 64GB of RAM, using Mosek~\cite{mosek} as the solver for the underlying linear and semidefinite programmes (see \cref{sec:methods} for an explanation of the methods implemented in \texttt{Capibara.jl}).
On average, each of the LHS and LHV volume estimates took around two days of computational runtime.
The details of the methods and associated parameters we used, as well as the generated data, are available at~\cite{gitExamplesCapibara}.

By analysing the tables, we observe, in the first place, that the fraction of separable states in our sampled dataset is $24.77\%$ (see \cref{tab:bounds_all_proj}), in good agreement with the analytical value $8/33 \approx 24.24\%$ found in~\cite{Huong2024SepVolume}.
The comparison between these values provides a simple way to roughly assess the uncertainty on our volume estimates due to finite statistics.
Since we expect the finite statistics uncertainties to be around the same order of magnitude also for the other estimates, such uncertainties seem to be in general less significant than the gaps between our lower and upper bounds for the volumes.

With a different purpose, our volume estimate of two-qubit states admitting an LHS model for all projective measurements can also be compared with values previously reported in the literature.
Interestingly, our estimate of a relative volume of unsteerable states between $\sim78\%$ and $\sim80\%$ is significantly higher than the $\sim 42\%$ lower bound previously reported in the literature~\cite{Cavalcanti2016GeneralMethod}.
This shows that there are many more entangled two-qubit states that cannot demonstrate steering than previously expected, and it illustrates the power of the current methods for deciding the steerability of two-qubit states~\cite{Nguyen2019LHSCriterion, Porto2026LP}.

In contrast, the methods for deciding whether a two-qubit state exhibits Bell nonlocality are significantly more limited.
First, notice that we can only construct an LHV model for around half of the more than $20\%$ of states which are not proven to admit an LHS model by the steering related methods.
Furthermore, and perhaps surprisingly, all the states in the dataset that are provably nonlocal violate the Clauser-Horne-Shimony-Holt (CHSH) inequality~\cite{chsh69} and less than $1\%$ of the states in the dataset do so.
Overall, we could neither construct an LHV model for all projective measurements, nor prove a Bell inequality violation for $\sim10\%$ of the sampled states.

Another contrast between steering and nonlocality observed in our estimates is related to how the volumes change with respect to the number of measurements performed by the parties.
Although it is known that there exist nonlocal two-qubit states that do not violate the CHSH inequality~\cite{collins04}, we could not certify any state with such a property in our dataset.
That is, every state for which we could prove a Bell inequality violation already displays nonlocality in the simplest Bell scenario, when Alice and Bob each perform two measurements.
On the other hand, in \cref{tab:bounds_steering_AB} we can clearly see that performing more measurements is very useful for the states in the dataset to display steering.

In fact, these results for Bell nonlocality disagree with values previously reported in the literature.
In~\cite{Sauer2021BellVolumes}, the authors also estimate the volume of states that violate certain Bell inequalities, and while our estimate for states violating the CHSH inequality is in good agreement with theirs, this is not the case for the $I_{3322}$ inequality~\cite{collins04}.
According to~\cite{Sauer2021BellVolumes}, around $\sim 7\%$ of the two-qubit states should violate $I_{3322}$, but in our dataset of $10^4$ randomly sampled states, fewer than $1\%$ do so (see $\mathrm{LHV}_3$ bounds in \cref{tab:bounds_nonlocality}).
Our results, and several independent checks we performed, suggest that~\cite{Sauer2021BellVolumes} overestimates the fraction of states that violate $I_{3322}$, and that it is extremely rare, with a uniform sampling according to the Hilbert-Schmidt metric, to obtain a state that does not violate CHSH and violates $I_{3322}$.

\begin{table}[ht]
\centering
\begin{tabular}{|l|c|c|}
\hline
Model & Lower bound & Upper bound \\
\hline
$\mathrm{SEP}$ & 0.2477 & 0.2477 \\\hline
$\mathrm{LHS}_{A \leftrightarrow B}$ & 0.7505 & 0.7643 \\\hline
$\mathrm{LHS}_{A \rightarrow B}$ & 0.7864 & 0.7992 \\\hline
$\mathrm{LHV}$ & 0.8829 & 0.9914 \\
\hline
\end{tabular}
\caption{Lower and upper bounds on the fractions of the sample that are separable, unsteerable or Bell local.
The notation $\mathrm{LHS}_{A \leftrightarrow B}$ is used to denote the class of states which are unsteerable both from Alice to Bob and from Bob to Alice.
Similarly, $\mathrm{LHS}_{A \rightarrow B}$ denotes the class of states that are unsteerable from Alice to Bob.
The LHS and LHV models are considered for all projective measurements.}
\label{tab:bounds_all_proj}
\end{table}

We remark that \cref{tab:bounds_all_proj} also gives an estimate of the relative volume of states exhibiting one-way steering~\cite{bowles14} in a given direction.
More precisely, between $2.21\%$ and $4.87\%$ of the sampled states are steerable from Bob to Alice and unsteerable from Alice to Bob.

\begin{table}[ht]
\centering

\begin{minipage}{0.48\textwidth}
\centering
\begin{tabular}{|l|c|c|}
\hline
Model & Lower bound & Upper bound \\\hline
$\mathrm{LHS}_{2}$ & 0.9756 & 0.9768 \\\hline
$\mathrm{LHS}_{3}$ & 0.9060 & 0.9254 \\\hline
$\mathrm{LHS}_{4}$ & 0.8149 & 0.8913 \\\hline
$\mathrm{LHS}_{A \rightarrow B}$ & 0.7864 & 0.7992 \\\hline
\end{tabular}
\caption{Lower and upper bounds on the fraction of the sample that is unsteerable from Alice to Bob.
The notation $\mathrm{LHS}_{A \rightarrow B}$ is used to represent the set of states which admit an LHS model from Alice to Bob under all projective measurements.
Meanwhile, a state belongs to $\mathrm{LHS}_{n}$ if Alice cannot steer Bob's state by performing any $n$ projective measurements.}
\label{tab:bounds_steering_AB}
\end{minipage}
\hfill
\begin{minipage}{0.48\textwidth}
\centering
\begin{tabular}{|l|c|c|}
\hline
Model & Lower bound & Upper bound \\\hline
$\mathrm{LHV}_{2}$ & 0.9914 & 0.9914 \\\hline
$\mathrm{LHV}_{3}$ & 0.9820 & 0.9914 \\\hline
$\mathrm{LHV}_{4}$ & 0.8911 & 0.9914 \\ \hline
$\mathrm{LHV}$ & 0.8829 & 0.9914 \\ \hline
\end{tabular}
\caption{Lower and upper bounds on the fraction of the sample that is Bell local.
A state is $\mathrm{LHV}$ if it admits an LHV model for all projective measurements of Alice and Bob.
The notation $\mathrm{LHV}_n$ is used to represent the set of states that do not violate any Bell inequality with at most $n$ settings per party, under projective measurements.
}
\label{tab:bounds_nonlocality}
\end{minipage}

\end{table}

\begin{figure}[h!]
    \centering
    \includegraphics[width=0.8\linewidth]{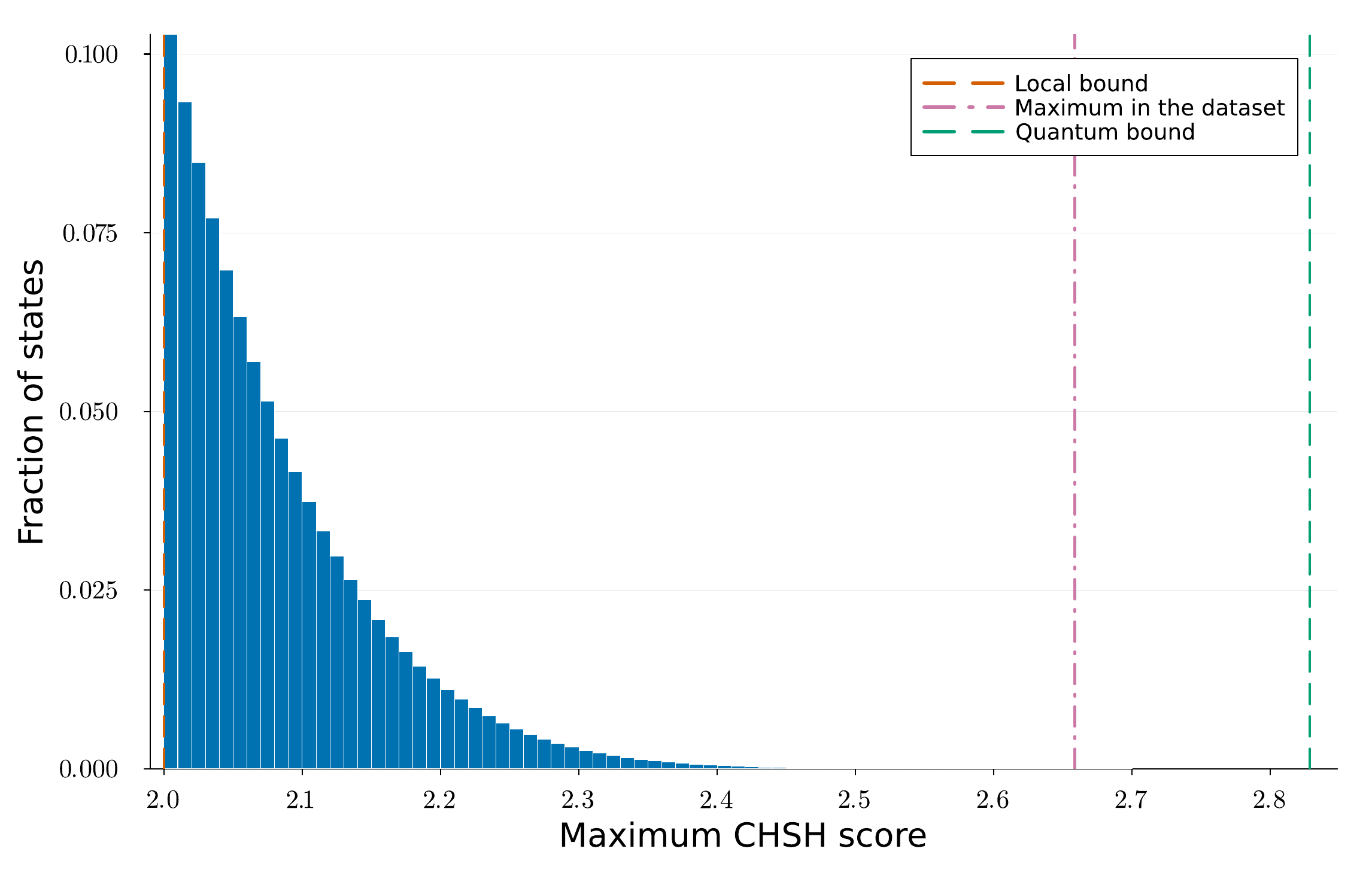}
    \caption{
        Histogram of the optimal CHSH scores of randomly sampled states, uniformly distributed according to the Hilbert-Schmidt metric.
        States that do not violate the CHSH inequality are not considered in the plot.
    }
    \label{fig:chsh_histogram}
\end{figure}

In addition to estimating these volumes, we study in more detail the violations of the CHSH inequality by randomly sampled states, as shown in \cref{fig:chsh_histogram}.
To construct \cref{fig:chsh_histogram}, we considered a new dataset of $10^7$ states that provably violate the CHSH inequality, also sampled uniformly according to the Hilbert-Schmidt metric, and displayed their maximal CHSH values, which can be easily computed via the Horodecki criterion~\cite{Horodecki1995CHSHCriterion}.
We observe that large violations of the CHSH inequality quickly become unlikely, and even considering a relatively large number of states in the dataset, the maximum CHSH score observed is somewhat far from Tsirelson's bound.

\subsection{Local models for partially entangled two-qubit states with different noise models}\label{sec:new_lhv_models}
We now turn our attention to the study of particular classes of quantum states, constructed from partially entangled pure two-qubit states with different noise models.
We are specifically interested in determining the critical visibility of steering and Bell nonlocality of such states under all projective measurements.
Unlike the previous section, we focus on a small number of examples of such states, which allows us to use much more powerful and demanding instances of the underlying computational methods.
Moreover, these families of states display symmetries that can be exploited for further optimisation of the computations.

Let $\ket{\phi_\theta}$ denote the partially entangled two-qubit pure state
\begin{align}
  \ket{\phi_\theta}\coloneqq \cos(\theta) \ket{00} + \sin(\theta) \ket{11},
\end{align}
and let us denote by $D^\eta$ the depolarising map with visibility $\eta$, which acts on a $d$-dimensional operator $A$ as
\begin{equation}
    D^\eta (A) = \eta A + (1 - \eta)\Tr(A) \frac{\id}{d}.
\end{equation}
In this section we investigate two families of states, which are obtained from the action of the depolarising map on partially entangled pure two-qubit states.
In the first place, we consider states of the form
\begin{equation}\label{eq:MM_states}
    D^\eta_{AB} \left(\ketbra{\phi_\theta}\right) = \eta \ketbra{\phi_\theta} + (1 - \eta) \frac{\id}{4},
\end{equation}
which can also be seen as a convex mixture of partially entangled pure states and the maximally mixed state.
Secondly, we consider a family of states constructed by applying the depolarising map only on one side of partially entangled states, which produces states of the form
\begin{equation}\label{eq:mafalda_states}
    \id ~\otimes D_B^\eta\left(\ketbra{\phi_\theta}\right) = \eta \ketbra{\phi_\theta} + (1 - \eta) \rho_\theta^A \otimes \frac{\id}{2}, 
\end{equation}
where $\rho_\theta^A = \Tr_B(\ketbra{\phi_\theta})$.

\begin{figure}[h]
    \centering
    \includegraphics[width=\linewidth]{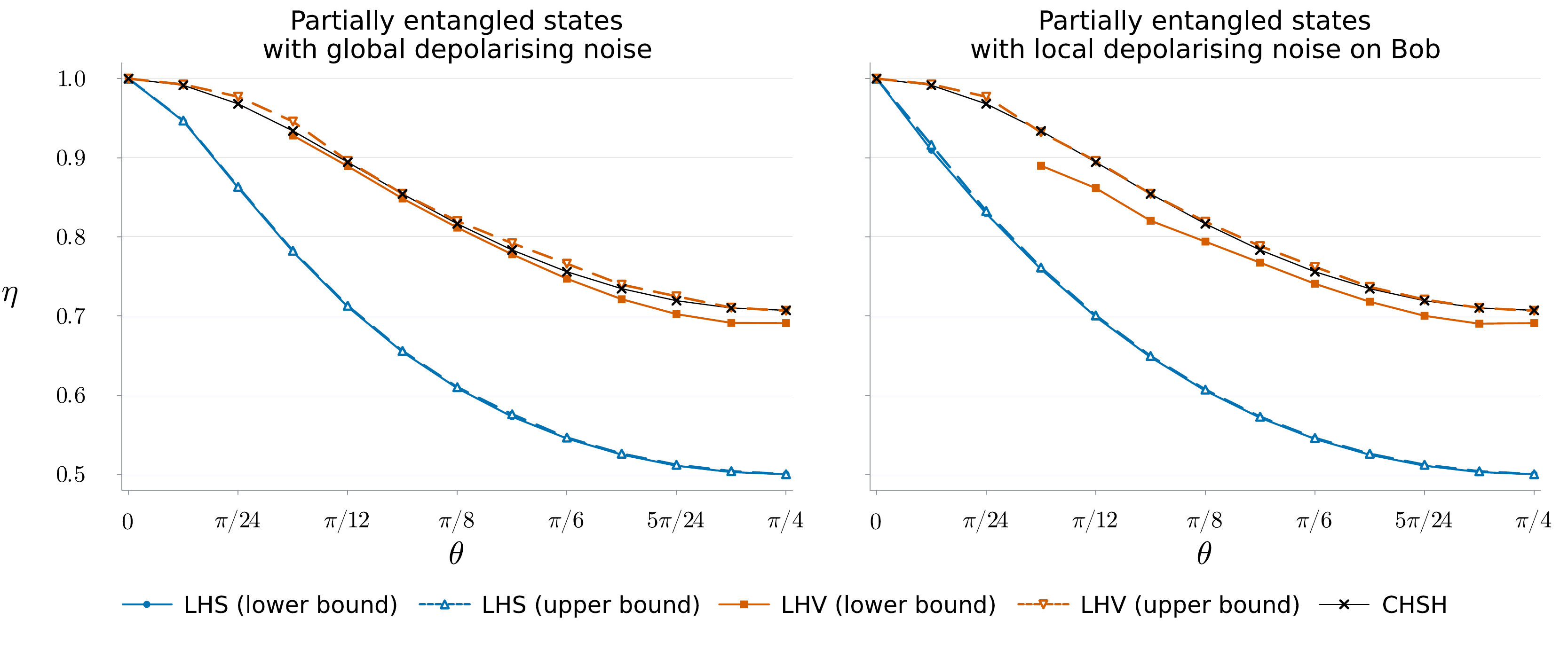}
    \caption{Critical visibilities of steering and nonlocality of partially entangled pure two-qubit states with different noise models, under projective measurements.
    On the left, we consider a fully depolarising noise (see \cref{eq:MM_states}), and on the right, a noise model given by the action of a depolarising map applied on Bob's side (see \cref{eq:mafalda_states}).}
    \label{fig:visibilitiesMandMM}
\end{figure}

In \cref{fig:visibilitiesMandMM} we exhibit lower and upper bounds on the critical visibilities of steering (from Alice to Bob) and nonlocality of several examples of states of the forms of \cref{eq:MM_states,eq:mafalda_states} under projective measurements.
The precise values of the computed bounds can be found in \cref{tab:partially_ent_states} in the Appendix.
For the bounds on the steering visibilities, we used a symmetrised version of the method proposed in~\cite{Nguyen2019LHSCriterion}, combined with a bisection algorithm.
For the chosen parameters, each run of the underlying linear programme (see~\cite{Nguyen2019LHSCriterion} and \cref{subsubsec:steering_all_proj}) took around 20 minutes using the same computational setup described in the previous section.
For the bounds on nonlocality visibilities, we used a version of the Frank-Wolfe algorithm proposed in~\cite{Designolle2023Grothendieck}.
The lower bounds were made analytical using the techniques presented in \cref{app:explicit_bounds,app:grothendieck}, and the upper bounds were certified by a violation of the Bell inequality returned by the algorithm.
The computations were run on a 16-core Intel$^\circledR$ Core™ Ultra 7 255H laptop with 64 GB of RAM.
For most states, each run of this algorithm took from 3 to 12 hours.
The exceptions are the bounds computed for the isotropic states, \cref{eq:MM_states,eq:mafalda_states} with $\theta = \pi/4$, which took a few months of computational time.
For more details on the parameters and methods we used, see \cref{app:explicit_bounds,app:grothendieck}, as well as~\cite{gitExamplesCapibara, GitHub}.

Interestingly, while the bounds for steering visibilities are very precise, with differences between lower and upper bounds that can barely be resolved in \cref{fig:visibilitiesMandMM}, the lower and upper bounds for nonlocality visibilities still display a significant gap.
Moreover, for the upper bounds on nonlocality visibilities, we notice that it is somewhat difficult to beat the bound obtained by violations of CHSH.
This highlights the fact, also suggested by the volume estimation of the previous section, that the methods for computing nonlocality visibilities are not at the same level as those for steering.

In particular, a substantial effort has been dedicated to closing the gap between lower and upper nonlocality visibility bounds for the so-called \textit{Werner states}~\cite{Werner1989LocalModel}, defined as
\begin{equation}\label{eq:werner_states}
    W(\eta) = \eta \ketbra{\Psi^-}  + (1 - \eta) \frac{\id}{4},
\end{equation}
where $\ket{\Psi^-} = \left(\ket{01} - \ket{10}\right)/\sqrt{2}$.
The LHV model we obtained in this work for \cref{eq:MM_states,eq:mafalda_states} when $\theta = \pi/4$ implies an LHV model for $W(0.69106)$ under all projective measurements.
More precisely, we rigorously certified that if
\begin{align}\label{eq:werner_lhv_visibility}
  \eta &\leq \resizebox{0.6\linewidth}{!}{$\frac{\KGThreeDenominator}{\KGThreeNumerator}$}
        \approx 0.6910630206081244,
\end{align}
then $W(\eta)$ admits an LHV model for all projective measurements.
This improves on the previously known LHV model for $W(0.6875)$ obtained with similar Frank-Wolfe methods~\cite{Designolle2023Grothendieck}.

Furthermore, due to the connection between the nonlocality of Werner states and a problem in pure mathematics formulated by Grothendieck~\cite{Grothendieck1956Constants, Tsirelson1987Grothendieck, Acin2006Grothendieck}, our LHV model also implies an upper bound on the Grothendieck constant of order three $K_G(3)$.
Moreover, using similar techniques we improve Krivine's bound on the Grothendieck constant of order four ${K_G(4)\leq\pi/2\approx 1.5708}$~\cite{Krivine1979Grothendieck}.
Our certified bounds read
\begin{align*}
  K_G(3) &\leq \resizebox{0.6\linewidth}{!}{$\KGThreeBound$}
          \approx 1.4470460293476795,\\
  K_G(4) &\leq \resizebox{0.6\linewidth}{!}{$\KGFourBound$}
          \approx 1.5340057734842624.
\end{align*}
See \cref{app:grothendieck} for details.

As we finalised this manuscript, stronger AI-powered upper and lower bounds on finite-order Grothendieck constants appeared in quick succession.
The upper bounds $K_G(3) \leq 1.44521575$ and $K_G(4) \leq 1.51898569$ were obtained in~\cite{Marseille2026Grothendieck}.
Just days later, Pokutta, who in recent weeks had regularly improved the best lower bound on $K_G(3)$, tightened both bounds on $K_G(3)$, obtaining $1.44434386 < K_G(3) < 1.44521524$~\cite{Pokutta2026FiniteOrder}.
These best currently known bounds on $K_G(3)$ imply that the nonlocality threshold of the Werner state under projective measurements lies in the interval $(0.69193, 0.69236)$.

\section{Methods}\label{sec:methods}
In this section we briefly discuss the methods implemented in \texttt{Capibara.jl} and used to obtain the results presented in the previous section.
Although the majority of these methods can in principle be applied to arbitrary bipartite states $\rho_{AB} \in \mathcal{D}\left(\mathbb{C}^{d_A} \otimes \mathbb{C}^{d_B}\right)$, in practice they are essentially restricted to low dimensionalities.
The implementations in \texttt{Capibara.jl}, in particular, are tailored for two-qubit states under projective measurements, the main object of study of this work.

Our discussion in this section is mostly focused on how to express such methods as optimisation problems, and in general we attempt to present the conceptual core idea as simply as we can, often adapting the original constructions.
Some of the more technical underlying details are omitted.
Moreover, this section is also not intended to provide practical instructions on how to use the functions implemented in \texttt{Capibara.jl}.
These instructions can be found in the package's documentation~\cite{gitCapibara}.

\subsection{Quantum steering}
We start by presenting the methods related to quantum steering.
In the first place, in \cref{subsubsec:steering_all_proj} we present methods that compute bounds on the critical steering visibility of any given input state $\rho_{AB}$ when subject to projective measurements $\eta_{\text{LHS}}(\rho_{AB})$, as defined in~\cref{eq:critical_visibility} (also, see \cref{def:unsteerability}).
In the following sections we then turn our attention to methods related to steering with finitely many measurements.
More specifically, in \cref{subsubsec:steering_finite} we aim to characterise whether a given two-qubit state is able to demonstrate steering when subject to any $n$ projective measurements (see \cref{def:unsteerability_finite}).
Finally, in \cref{subsubsec:steering_inequaities} we discuss methods related to computing bounds of steering inequalities~\cite{Uola2020ReviewSteering}.

\subsubsection{Unsteerability under all projective measurements}\label{subsubsec:steering_all_proj}
The methods discussed in this section compute lower and upper bounds for
\begin{equation}
    \tag{\ref{eq:critical_visibility}}
    \eta_{\mathrm{LHS}}(\rho_{AB}) = \max\{ \eta \in [0,1] ~|~ \eta\rho_{AB} + (1 - \eta) \rho_{\text{noise}} \in \text{LHS}\},
\end{equation}
where $\rho_{AB} \in \mathcal{D}(\mathbb{C}^{d_A} \otimes \mathbb{C}^{d_B})$ is any input bipartite state, $\rho_{\text{noise}}\in \mathcal{D}(\mathbb{C}^{d_A} \otimes \mathbb{C}^{d_B})$ is a fixed bipartite state that can usually also be chosen by the user, and we use the notation $\rho \in \text{LHS}$ to denote that $\rho$ is unsteerable, according to \cref{def:unsteerability}.
In the literature, three methods are mostly used for doing so.
The first one is a method based on semidefinite programming (SDP), proposed in~\cite{Hirsch2016AlgorithmicConstruction, Cavalcanti2016GeneralMethod}.
The second method relaxes such SDPs into linear programmes (LPs) with exponentially fewer variables and has been recently proposed in~\cite{Porto2026LP}.
The third method is tailored for two-qubit states, based on the computation of a quantity termed the \textit{critical radius} of the input state $\rho_{AB}$, and it has been proposed in~\cite{Nguyen2019LHSCriterion} (see also~\cite{Steinberg2025Activation} for an extension in which the steering party performs dichotomic measurements on a qudit).

While all three methods compute lower and upper bounds that converge to $\eta_{\text{LHS}}(\rho_{AB})$, in practice the critical radius method from~\cite{Nguyen2019LHSCriterion} and the linear programming-based method from~\cite{Porto2026LP} supersede the original semidefinite programming-based method of~\cite{Hirsch2016AlgorithmicConstruction, Cavalcanti2016GeneralMethod} for two-qubit states.
In turn, a comparison between the LP method and the critical radius method reveals that they have very similar performances, and the choice of which of the two should be used depends mostly on the goals of the user.
On the one hand, the LP method shows some time instabilities in some instances, but it is more flexible in the sense that it allows the user to choose $\rho_{\text{noise}}$ in \cref{eq:critical_visibility}, is arguably simpler to understand, and generally produces slightly better upper bounds for $\eta_{\text{LHS}}$, which can easily be certified by the violation of a steering inequality.
On the other hand, the critical radius method is more time-stable, and it generally produces slightly better lower bounds on $\eta_{\text{LHS}}$, but it does not allow the user to choose $\rho_{\text{noise}}$ in \cref{eq:critical_visibility}.
Overall, the bounds both methods produce in the same runtime are quite similar, and for a more in-depth comparison we refer the reader to~\cite{Porto2026LP}.

\paragraph{A semidefinite programming formulation based on~\cite{Hirsch2016AlgorithmicConstruction, Cavalcanti2016GeneralMethod}:}
In the first place, notice that given any bipartite state $\rho_{AB} \in \mathcal{D}(\mathbb{C}^{d_A} \otimes \mathbb{C}^{d_B})$, one direct way to compute an upper bound on $\eta_{\text{LHS}}(\rho_{AB})$ using semidefinite programming is to choose a finite set of $d_A$-dimensional projective measurements, which we denote by $\{M_{a \vert x}\}$, where $a \in \{1, \ldots, d_A\}$, $x \in \{1, \ldots, m\}$, and to compute the following SDP~\cite{skrzypczyk14, Uola2020ReviewSteering}
\begin{align} \label{eq:steering_SDP}
  \eta_{\text{SDP}}(\rho_{AB}, \{M_{a \vert x}\}) = \max \; &\eta \\
  \text{s.t.} \; &\Tr_A\left[M_{a \vert x} \otimes \1 \left(\eta \rho_{AB} + (1-\eta) \rho_\text{noise}\right)\right] = \sum_{\lambda = 1}^{d_A^m} D(a \vert x, \lambda)\sigma_\lambda, \quad \forall a, x\nonumber\\
  &\sigma_\lambda \geq 0, \quad \forall \lambda \in \{1, \ldots, d_A^m\},\qquad 0\leq\eta\leq1,\nonumber
\end{align}
where $D(a \vert x, \lambda)$ are deterministic probability distributions, defined via $D(a \vert x, \lambda) = \delta_{a, f_\lambda(x)}$, where the function $f_\lambda: \{1, \ldots, m\} \rightarrow \{1, \ldots, d_A\}$ assigns the outcome $f_\lambda(x)$ to the measurement $x$.
For any set of valid projective measurements $\{M_{a \vert x}\}$, it follows that
\begin{equation}\label{eq:sdp_lhs_upper}
    \eta_{\text{LHS}}(\rho_{AB}) \leq \eta_{\text{SDP}}(\rho_{AB}, \{M_{a \vert x}\}),
\end{equation}
and thus an upper bound on $\eta_{\text{LHS}}(\rho_{AB})$ can be established.

The SDP above is also the basis for the method proposed in~\cite{Hirsch2016AlgorithmicConstruction, Cavalcanti2016GeneralMethod} to compute lower bounds on $\eta_{\text{LHS}}(\rho_{AB})$.
By constructing a finite outer approximation of the continuous set of all projective measurements, one can use the same SDP to construct LHS models for all projective measurements.
This is the case because a convexity argument can be used to show that an LHS model for such a finite outer approximation, which can be established via the SDP of \cref{eq:steering_SDP}, leads to an LHS model for all projective measurements.

More precisely, consider a set $\{Q_{a \vert x}\}$ of hermitian operators acting on $\mathbb{C}^{d_A}$ and indexed by $a \in \{1, \ldots, d_A\}$, $x \in \{1, \ldots, m\}$, not necessarily positive semidefinite, satisfying $\sum_{a=1}^{d_A} Q_{a \vert x} = \1$ for every $x$.
Moreover, assume that every $d_A$-dimensional rank-one measurement $\mathbf{N} = \{N_a\}$ can be written as a convex combination of $\{Q_{a \vert x}\}$, i.e.,
\begin{equation}\label{eq:measurements_outer}
    N_a = \sum_{x =1}^m q_x Q_{a \vert x},
\end{equation}
where $q_x \geq 0$ for all $x$, and $\sum_{x =1}^m q_x = 1$.
If the assemblage $\sigma_{a \vert x} = \Tr_A\left(Q_{a \vert x} \otimes \1 ~\rho\right)$ admits an LHS model, this model can be extended to all projective measurements, i.e., $\rho$ is unsteerable with respect to all projective measurements.
Therefore, $\eta_{\text{SDP}}(\rho_{AB}, \{Q_{a \vert x}\})$ computed via \cref{eq:steering_SDP} is a lower bound on the critical visibility of steering of $\rho_{AB}$, that is
\begin{equation}\label{eq:sdp_lhs_lower}
    \eta_{\text{LHS}}(\rho_{AB}) \geq \eta_{\text{SDP}}(\rho_{AB}, \{Q_{a \vert x}\}).
\end{equation}

Therefore, \cref{eq:sdp_lhs_upper} and \cref{eq:sdp_lhs_lower} establish how the SDP given by \cref{eq:steering_SDP} can be used to compute both lower and upper bounds on $\eta_{\text{LHS}}(\rho_{AB})$.
The quality of these bounds is dictated by the measurements $\{M_{a \vert x}\}$ and ``quasi-measurements'' $\{Q_{a \vert x}\}$, and the more measurements are taken, i.e., the larger $m$, the better the computed bounds~\cite{Hirsch2016AlgorithmicConstruction, Cavalcanti2016GeneralMethod}.
However, a significant practical limitation for obtaining good bounds with this method is that the number of variables of the SDP given by \cref{eq:steering_SDP} grows exponentially with $m$.
The method we discuss next proposes one way to circumvent this scalability problem that works particularly well for two-qubit states.

\paragraph{A linear programming formulation based on~\cite{Porto2026LP}:} The main motivation for the method proposed in~\cite{Porto2026LP} is avoiding the exponential scaling of the SDP given by \cref{eq:steering_SDP} with the number of measurements $m$.
To do so, its core idea is to fix not only a set of $d_A$-dimensional measurements $\{M_{a \vert x}\}$, but also a finite set of $d_B$-dimensional states $\{\rho_\lambda\}_{\lambda = 1}^{n}$, in order to compute the following linear programme
\begin{align}\label{eq:steering_LP}
  \eta_{\text{LP}}(\rho_{AB}, \{M_{a \vert x}\}, \{\rho_\lambda\}) = \max \; &\eta \\
  \text{s.t.} \; &\Tr_A\left[M_{a \vert x} \otimes \1 \left(\eta \rho_{AB} + (1-\eta) \rho_\text{noise}\right)\right] = \sum_{\lambda = 1}^{n} p(\lambda, a \vert x)\rho_\lambda, \quad \forall a, x\nonumber\\
  &p(\lambda, a \vert x) \geq 0, \quad \forall \lambda,\qquad 0\leq\eta\leq1,\nonumber\\
  &\sum_{a = 1}^{d_A} p(\lambda, a \vert x) = \sum_{a = 1}^{d_A} p(\lambda, a \vert x'), \quad \forall \lambda, a, x, x'.\nonumber
\end{align}
Unlike \cref{eq:steering_SDP}, in the LP above we do not need to explicitly list the deterministic probability distributions $D(a \vert x, \lambda)$.
This was the source of the exponential scaling with $m$ in \cref{eq:steering_SDP}, and the LP given by \cref{eq:steering_LP} is precisely constructed to avoid it~\cite{Porto2026LP}.

Similarly to the SDP given by \cref{eq:steering_SDP}, the LP given by \cref{eq:steering_LP} can also be used to compute both upper and lower bounds on $\eta_{\text{LHS}}(\rho_{AB})$.
On the one hand, in order to obtain upper bounds on $\eta_{\text{LHS}}(\rho_{AB})$, consider a set of hermitian unit trace operators $\{\chi_\lambda\}_{\lambda = 1}^n$, not necessarily positive semidefinite, that act on $\mathbb{C}^{d_B}$ and whose convex hull contains all $d_B$-dimensional states.
That is, the set $\{\chi_\lambda\}$ is such that for any $d_B$-dimensional state $\sigma_B \in \mathcal{D}(\mathbb{C}^{d_B})$ there exists $q_\lambda \geq 0$ with $\sum_{\lambda = 1}^n q_\lambda = 1$ for which
\begin{equation}\label{eq:states_outer}
    \sigma_B = \sum_{\lambda = 1}^n q_\lambda \chi_\lambda.
\end{equation}
Now, consider a set of rank-one $d_A$-dimensional measurements $\{M_{a \vert x}\}$ indexed by $a\in\{1,\ldots,d_A\}$ and $x \in \{1, \ldots, m\}$, i.e., $M_{a \vert x} \geq 0$ and $\sum_{a = 1}^{d_A} M_{a \vert x} = \id$ for every $x$.
Then, it holds that
\begin{equation}
    \eta_{\text{LHS}}(\rho_{AB}) \leq \eta_{\text{LP}}(\rho_{AB}, \{M_{a \vert x}\}, \{\chi_\lambda\}).
\end{equation}
On the other hand, a lower bound on $\eta_{\text{LHS}}(\rho_{AB})$ can be obtained via
\begin{equation}
    \eta_{\text{LHS}}(\rho_{AB}) \geq \eta_{\text{LP}}(\rho_{AB}, \{Q_{a \vert x}\}, \{\rho_\lambda\}),
\end{equation}
where $\{\rho_\lambda\}$ is a set of $d_B$-dimensional quantum states and $\{Q_{a \vert x}\}$ is a set of hermitian operators acting on $\mathbb{C}^{d_A}$, normalised as $\sum_{a = 1}^{d_A} Q_{a \vert x} = \id$, and that contains any $d_A$-dimensional rank-one measurement in its convex hull (see \cref{eq:measurements_outer} and the paragraph above it).

By avoiding the exponential scaling with the number of measurements in the set $\{M_{a \vert x}\}$ (or $\{Q_{a \vert x}\}$), the linear programme given by \cref{eq:steering_LP} can be run on a standard computer in a few seconds using sets with hundreds of measurements.
In return, the more significant difficulty of obtaining good bounds with the LP above is related to obtaining finite sets $\{\rho_\lambda\}$ which are good approximations for the whole set of $d_B$-dimensional states.

In the case $d_B = 2$, the state space is simply the Bloch ball, for which good finite approximations have been previously studied in the literature under several figures of merit (see, for example,~\cite{HardinSloane_spherical_codes}).
Therefore, for the case of two-qubit states, the LP above is a particularly useful method, as it leads to much better bounds than those predicted by the previous method given in \cref{eq:steering_SDP}~\cite{Porto2026LP}.
An extensive discussion on the linear programme~\eqref{eq:steering_LP}, which includes comparisons with other methods, can be found in~\cite{Porto2026LP}.

Notice that both the linear programming method just presented and the semidefinite programming method discussed before can be applied using any two-qubit state as $\rho_{\text{noise}}$.
However, for computing lower bounds on $\eta_{\text{LHS}}(\rho_{AB})$, these methods do not work well in practice when Alice's reduced state $\Tr_B\left(\rho_{\text{noise}}\right)$ has high purity.
This is because to compute such lower bounds, the methods use ``quasi-measurements'', whose elements are not positive semidefinite and may lead to negative probabilities when applied to sufficiently pure states.

\paragraph{The critical-radius method~\cite{Nguyen2019LHSCriterion}:}
The methods discussed above share a simple core idea, namely, to analyse the existence of a local hidden-state model for all projective measurements by analysing the existence of a model for well-chosen finite sets of measurements.
In turn, the method proposed in~\cite{Nguyen2019LHSCriterion} relies on a different idea, tailored for two-qubit states, that can also be used to construct a linear programme for computing bounds on $\eta_{\text{LHS}}(\rho_{AB})$ for any $\rho_{AB} \in \mathcal{D}\left(\mathbb{C}^2 \otimes \mathbb{C}^2\right)$ (see Ref.~\cite[Appendix~C]{Steinberg2025Activation} for dichotomic measurements on a qudit steering a qubit).
While the original work~\cite{Nguyen2019LHSCriterion} is very complete and includes a plethora of results, our discussion is focused on the aspects relevant for the implementation of the method as a linear programme.

Let us consider an entangled two-qubit state $\rho_{AB} \in \mathcal{D}(\mathbb{C}^2 \otimes \mathbb{C}^2)$, and let us denote by $\rho_B$ Bob's reduced state, i.e., $\rho_B = \Tr_A\left(\rho_{AB}\right)$.
It can be shown that $\rho_{AB}$ demonstrates steering if and only if the state 
\begin{equation}\label{eq:rho_canonical}
    \tilde{\rho}_{AB} = \frac{\left(\id \otimes \rho_B^{-1/2}\right)\rho_{AB}\left(\id \otimes \rho_B^{-1/2}\right)}{\Tr[\left(\id \otimes \rho_B^{-1/2}\right)\rho_{AB}\left(\id \otimes \rho_B^{-1/2}\right)]}
\end{equation}
also demonstrates steering~\cite{bowles15b}.
Therefore, we can concentrate our steerability analysis on the state $\tilde{\rho}_{AB}$, for which Bob's marginal $\tilde{\rho}_B = \id/2$ is maximally mixed.

As in the linear programming-based method discussed above, let us try to construct an LHS model for $\tilde{\rho}_{AB}$ using only a fixed finite set $\{\rho_\lambda\}_{\lambda = 1}^n$ of hidden states.
To do so, once $\tilde{\rho}_{AB}$ and $\{\rho_\lambda\}_{\lambda = 1}^n$ are fixed, we must look for a probability distribution $\pi(\lambda)$ over $\lambda \in \{1, \ldots, n\}$, and probability distributions $p(a \vert \boldsymbol{M}, \lambda)$ for each $\lambda$ and each projective measurement $\boldsymbol{M} = \{M_1, M_2\}$ of Alice, such that
\begin{equation}\label{eq:lhs_finite_hidden_states}
     \Tr_A \left(M_a \otimes \id~\tilde{\rho}_{AB}\right) = \sum_{\lambda = 1}^n \pi(\lambda)p(a \vert \boldsymbol{M}, \lambda) \rho_\lambda.
\end{equation}

To better understand the method proposed in~\cite{Nguyen2019LHSCriterion} it is convenient to reformulate the question of the existence of such an LHS model in a slightly different way.
In order to do so, consider the set
\begin{equation}
    \varepsilon(\tilde{\rho}_{AB}) = \left\{\Tr_A\left(M \otimes \id~\tilde{\rho}_{AB}\right) \middle\vert M \in \mathcal{D}\left(\mathbb{C}^2\right)\right\},
\end{equation}
of the unnormalised states that Alice can steer Bob's state to, using measurements whose elements lie in the Bloch ball~\cite{Jevtic2014SteeringEllipsoids}.
Notice that this is the convex hull of the states that Alice can steer Bob's state to using rank-one projective measurements.
Additionally, for any probability distribution $\pi(\lambda)$, consider the set of unnormalised states of Bob that can be covered by an LHS model using $\pi(\lambda)$ and $\{\rho_\lambda\}$
\begin{equation}
    \kappa(\pi, \{\rho_\lambda\}) = \left\{\sum_{\lambda = 1}^n \pi(\lambda)t_\lambda \rho_\lambda~\middle\vert~0 \leq t_\lambda \leq 1 \right\}.
\end{equation}
With these definitions, an LHS model for $\tilde{\rho}_{AB}$ using $\{\rho_\lambda\}$ as hidden states exists if and only if there exists a probability distribution $\pi(\lambda)$ satisfying
\begin{equation}\label{eq:consistency_pi}
    \sum_{\lambda = 1}^n \pi(\lambda)\rho_\lambda = \frac{\id}{2}
\end{equation}
and such that
\begin{equation}\label{eq:epsilon_subset_capacity}
    \varepsilon(\tilde{\rho}_{AB}) \subseteq \kappa(\pi, \{\rho_\lambda\}).
\end{equation}

The set inclusion in \cref{eq:epsilon_subset_capacity} can be rewritten in a more practical way.
Notice that for any entangled $\tilde{\rho}_{AB}$, the linear map $\Gamma(M) = \Tr_A\left(M \otimes \id~\tilde{\rho}_{AB}\right)$ is invertible~\cite{Nguyen2019LHSCriterion}.
Therefore, \cref{eq:epsilon_subset_capacity} holds if and only if the set $\Gamma^{-1}\left(K\left(\pi, \{\rho_\lambda\}\right)\right)$ contains the Bloch ball, i.e., $\mathcal{D}\left(\mathbb{C}^2\right) \subseteq \Gamma^{-1}\left(K\left(\pi, \{\rho_\lambda\}\right)\right)$.
This means that to check that an LHS model for $\tilde{\rho}_{AB}$ exists with distribution $\pi$ over the set of states $\{\rho_\lambda\}$, we just need to verify that the set $\Gamma^{-1}\left(K(\pi, \{\rho_\lambda\})\right)$ contains the Bloch ball.
Or, in other words, we just need to verify that the radius of the largest Bloch ball inscribed in $\Gamma^{-1}\left(K(\pi, \{\rho_\lambda\})\right)$ is at least equal to one.

The method proposed in~\cite{Nguyen2019LHSCriterion} consists of a linear programme that finds the probability distribution $\pi(\lambda)$ satisfying \cref{eq:consistency_pi} and for which the radius of the Bloch ball inscribed in $\Gamma^{-1}\left(K(\pi, \{\rho_\lambda\})\right)$ is the largest possible.
We refer to this radius as the \textit{critical radius} of the state $\tilde{\rho}_{AB}$ when the hidden states are restricted to be $\{\rho_\lambda\}$, and we denote it by $r(\tilde{\rho}_{AB}, \{\rho_\lambda\})$.
The linear programme that computes such a radius reads
\begin{align}\label{eq:steering_critical_radius}
  r(\tilde{\rho}_{AB}, \{\rho_\lambda\}) = \max \; &r \\
  \text{s.t.} \; & \sum_{\lambda = 1}^n \pi(\lambda)\frac{\vert \vec{n}_i \cdot \vec{b}_\lambda - \beta_i\vert}{\| T\vec{n}_i - \beta_i \vec{a} \|}  \geq r, \quad \forall i \in \left\{1, \ldots, \binom{n}{3}\right\}\nonumber\\
  &\pi(\lambda) \geq 0, \quad\forall \lambda \in \{1, \ldots, n\}\nonumber\\
  &\sum_{\lambda = 1}^n \pi(\lambda)\rho_\lambda = \frac{\id}{2},\nonumber\\
  &\sum_{\lambda=1}^n \pi(\lambda) = 1,\nonumber
\end{align}
where $\vec{a}$ is Alice's Bloch vector, whose components are given by $a_i = \Tr(\sigma_i \otimes \id~\tilde{\rho}_{AB})$, $T$ is a $3 \times 3$ matrix defined by $T_{ij} = \Tr(\sigma_i \otimes \sigma_j~\tilde{\rho}_{AB})$, $\vec{b}_\lambda$ is the Bloch vector of the state $\rho_\lambda$, and for each $i \in \{1, \ldots, \binom{n}{3}\}$, $\vec{n}_i$ and $\beta_i$ define a plane $\vec{n}_i \cdot \vec{v} = \beta_i$ that passes through three vectors $\vec{b}_\lambda$.
Taking all triples of vectors $\vec{b}_\lambda$ and defining the planes that pass through them fixes all $\vec{n}_i$ and $\beta_i$.
We refer the reader who is interested in the technical details behind the linear programme above to~\cite[Appendix U]{Nguyen2019LHSCriterion}.

If we take $\rho_{\text{noise}} = \frac{\id}{2} \otimes \rho_B$, the linear programme above provides a direct lower bound on $\eta_{\text{LHS}}(\rho_{AB})$, namely,
\begin{equation}
    \eta_{\text{LHS}}(\rho_{AB}) \geq r(\tilde{\rho}_{AB}, \{\rho_\lambda\}),
\end{equation}
where $\tilde{\rho}_{AB}$ is defined in \cref{eq:rho_canonical}.
Moreover, if we take a set of hermitian unit trace operators $\{\chi_\lambda\}_{\lambda = 1}^n$ acting on $\mathbb{C}^{2}$, not necessarily positive semidefinite, and that contains the set of states $\mathcal{D}\left(\mathbb{C}^{2}\right)$ in its convex hull (see \cref{eq:states_outer}), it follows that
\begin{equation}
    \eta_{\text{LHS}}(\rho_{AB}) \leq r(\tilde{\rho}_{AB}, \{\chi_\lambda\}).
\end{equation}
Notice that this is only true for the fixed noise $\rho_{\text{noise}} = \id/2 \otimes \rho_B$, see \cref{eq:critical_visibility}.
The use of this method for computing critical visibilities with respect to other noise states can be done by running the linear programme~\eqref{eq:steering_critical_radius} multiple times, using a bisection method~\cite{Nguyen2019LHSCriterion}.

\subsubsection{Unsteerability under finite sets of measurements}\label{subsubsec:steering_finite}
The methods discussed in the previous section aim at understanding whether a state $\rho_{AB}$ can demonstrate steering under projective measurements.
If it is the case that $\rho_{AB}$ is steerable, an interesting question is that of \textit{how many} measurements Alice needs to perform on $\rho_{AB}$ so that steering is observed.
The methods we discuss in this section, which were proposed in~\cite{bavaresco17}, are tailored for tackling this question.
More specifically, therein are computed lower and upper bounds on
\begin{equation}\label{eq:critical_visibility_finite_lhs}
   \eta_{\mathrm{LHS}_n}(\rho_{AB}) = \max\{ \eta \in [0,1] ~|~ \eta\rho_{AB} + (1 - \eta) \rho_{\text{noise}} \in \text{LHS}_n\},
\end{equation}
where the notation $\rho \in \text{LHS}_n$ is used to denote the fact that for any set of $n$ projective measurements that Alice may perform on $\rho$, the resulting assemblage does not demonstrate steering.

Inspired by the previous section, a simple way to compute an upper bound on $\eta_{\mathrm{LHS}_n}(\rho_{AB})$ is to choose a set of $n$ projective measurements $\{M_{a \vert x}\}_{x = 1}^n$ and to compute the SDP given by \cref{eq:steering_SDP}.
That is,
\begin{equation}
    \eta_{\mathrm{LHS}_n}(\rho_{AB}) \leq \eta_{\text{SDP}}(\rho_{AB}, \{M_{a \vert x}\}_{x=1}^n).
\end{equation}
Although valid upper bounds are produced for any choice of measurements $\{M_{a \vert x}\}_{x = 1}^n$, their tightness depends strongly on this choice.
Thus, the main difficulty of obtaining good bounds lies in choosing a good set of $n$ measurements $\{M_{a \vert x}\}_{x = 1}^n$.

One simple way to heuristically improve these bounds is to perform an alternating optimisation procedure, as proposed in~\cite{bavaresco17}.
For any initial choice of measurements $\{M_{a \vert x}\}_{x = 1}^n$, the SDP~\eqref{eq:steering_SDP} also computes a \textit{steering inequality}, i.e., a set of hermitian operators $\{W_{a \vert x}\}$ such that $\sum_{a, x} \Tr\left(W_{a \vert x} \sigma_{a \vert x}\right) \leq 0$ for any assemblage $\{\sigma_{a \vert x}\}$ that admits an LHS model.
Then, using another SDP (see~\cite{bavaresco17}) or using the method described in the next section, one can compute the measurements $\{M'_{a \vert x}\}_{x = 1}^n$ which optimise the value of the expression $\sum_{a, x} \Tr\!\left[W_{a \vert x} \Tr_A\bigl((M'_{a \vert x} \otimes \id)\rho_{AB}\bigr)\right]$.
One can then run again the SDP~\eqref{eq:steering_SDP}, obtain a new inequality, and repeat this procedure until convergence is reached.
While this method offers no guarantees that the final bound is optimal, it is often helpful to improve loose initial upper bounds.

Another way to obtain better upper bounds that works particularly well for small $n$ is to choose a well distributed set of $m > n$ measurements $\{M_{a \vert x}\}_{x = 1}^m$, to run the SDP~\eqref{eq:steering_SDP} for every subset of $\{M_{a \vert x}\}_{x = 1}^m$ containing $n$ measurements, and then to take the minimum over the values obtained with each of these SDPs.
That is,
\begin{equation}
    \eta_{\mathrm{LHS}_n}(\rho_{AB}) \leq \min_{\substack{X \subseteq \{1, \ldots, m\}\\
    \vert X \vert = n}}\eta_{\text{SDP}}(\rho_{AB}, \{M_{a \vert x}\}_{x \in X}).
\end{equation}
As the number of subsets of $m$ with $n$ elements rapidly grows with $n$, the number of SDPs to compute also rapidly grows.

Interestingly, this idea can also be used to compute a lower bound on $\eta_{\mathrm{LHS}_n}(\rho_{AB})$.
Consider a set $\{Q_{a \vert x}\}$ of hermitian operators acting on $\mathbb{C}^{d_A}$ indexed by $a \in \{1, \ldots, d_A\}$, $x \in \{1, \ldots, m\}$, not necessarily positive semidefinite, satisfying $\sum_{a=1}^{d_A} Q_{a \vert x} = \1$ for every $x$ and such that any $d_A$-dimensional rank-one measurement $\mathbf{N} = \{N_a\}$ can be written as a convex combination of $\{Q_{a \vert x}\}$, see \cref{eq:measurements_outer}.
Then, it follows that~\cite{bavaresco17}
\begin{equation}
    \eta_{\mathrm{LHS}_n}(\rho_{AB}) \geq \min_{\substack{X \subseteq \{1, \ldots, m\}\\
    \vert X \vert = n}}\eta_{\text{SDP}}(\rho_{AB}, \{Q_{a \vert x}\}_{x \in X}).
\end{equation}
Once more, the largest limitation of this method is that the number of SDPs to compute rapidly grows with $n$, and thus it can only be implemented in practice for small $n$.

\subsubsection{Steering inequalities}\label{subsubsec:steering_inequaities}
Steering inequalities often represent the simplest way to certify the steerability of a quantum state.
As briefly mentioned in the last section, a steering inequality is an expression of the form
\begin{equation}
    \sum_{a, x} \Tr(W_{a \vert x} \sigma_{a \vert x}) \leq \beta,
\end{equation}
which is satisfied by any steering assemblage $\{\sigma_{a \vert x}\}$ that admits an LHS model.
There, $\{W_{a \vert x}\}$ is a set of hermitian operators and $\beta$ is a real number, referred to as the unsteerable bound of the inequality.
Therefore, if we have measurements $\{M_{a \vert x}\}$ for which the assemblage $\sigma_{a \vert x} = \Tr_A(M_{a \vert x} \otimes \id~\rho_{AB})$ achieves $\sum_{a, x} \Tr(W_{a \vert x} \sigma_{a \vert x}) > \beta$, this constitutes a proof that the state $\rho_{AB}$ is steerable.

In light of this, in this section we discuss how to compute the unsteerable bound of a steering inequality with given coefficients $\{W_{a \vert x}\}$, as well as how to compute the maximum value of an inequality expression that can be achieved by any fixed quantum state $\rho_{AB}$.
That is, how to find the optimal measurements to be performed on $\rho_{AB}$ in order to achieve the best score with the inequality coefficients.

In the first place, the unsteerable bound of an inequality whose expression is given by $\{W_{a \vert x}\}$, where $a \in \{1, \ldots, k\}$ and $x \in \{1, \ldots, m\}$ can be written as
\begin{equation}
    \beta = \max_{f:\{1, \ldots, m\} \rightarrow \{1, \ldots k\}} \lambda_{\max}\!\left(\sum_x W_{f(x)\vert x}\right),
\end{equation}
where $\lambda_{\max}$ denotes the largest eigenvalue~\cite{Uola2020ReviewSteering}.
Therefore, computing such a bound amounts to enumerating all the functions $f:\{1, \ldots, m\} \rightarrow \{1, \ldots k\}$ and computing the maximum eigenvalue of a matrix, which can be easily done computationally.
The largest obstruction in computing such a bound is the scaling of the number of functions $f$, which is exponential in $m$.

As noticed in~\cite{quintino14} (see also~\cite{Liang2007BellBounds}), the optimal score that a quantum state $\rho_{AB}$ can achieve in a given inequality with coefficients $\{W_{a \vert x}\}$ can be found using a single SDP.
However, since we are only interested in the case of two-qubit states under dichotomic measurements, i.e., $a \in \{1,2\}$, this problem can be more efficiently solved, also via a computation of maximum eigenvalues~\cite{Pal2010I3322, Werner2001BellIneqs&Ent}.
To do so, notice that an optimum can be attained using either rank-one projective measurements or the deterministic measurements $\{\id, 0\}$ or $\{0, \id\}$, as these are the only extremal dichotomic qubit measurements~\cite{dariano05}.
Thus, if we write
\begin{align}
    \sum_x\sum_{a = 1}^2 \Tr(W_{a \vert x} \Tr_A\left(M_{a \vert x} \otimes \id~\rho_{AB}\right)) &= \sum_x\sum_{a=1}^2 \Tr(M_{a \vert x} \otimes W_{a \vert x}~\rho_{AB})\\
    &= \sum_x\left[\Tr(M_{1\vert x} \otimes (W_{1 \vert x} - W_{2 \vert x})~\rho_{AB}) + \Tr(\id \otimes W_{2 \vert x} ~\rho_{AB})\right]\nonumber\\
    &=\sum_x\left[\Tr(M_{1\vert x} \tau_x) + \Tr(\id \otimes W_{2 \vert x} ~\rho_{AB})\right]\nonumber,
\end{align}
where $\tau_x = \Tr_B\left(\id \otimes (W_{1 \vert x} - W_{2 \vert x})~\rho_{AB}\right)$,
the optimisation over the measurements $\{M_{a \vert x}\}$ can be done via
\begin{equation}\label{eq:inequality_score_with_eigvals}
    \max_{\{M_{a \vert x}\}}\sum_x\sum_{a = 1}^2 \Tr\left(M_{a \vert x} \otimes W_{a \vert x}~\rho_{AB}\right) = \sum_x \bigl[\max\{\Tr(\tau_x),\lambda_{\max} (\tau_x), 0\} +  \Tr(\id \otimes W_{2 \vert x} ~\rho_{AB})\bigr].
\end{equation}
For any fixed $x$, if $\Tr(\tau_x) = \max\{\Tr(\tau_x),\lambda_{\max} (\tau_x), 0\}$, the optimal measurement $x$ is given by $M_{1 \vert x} = \id$, $M_{2 \vert x} = 0$.
If, on the other hand, $0 = \max\{\Tr(\tau_x),\lambda_{\max} (\tau_x), 0\}$, the optimal measurement is $M_{1 \vert x} = 0$, $M_{2 \vert x} = \id$.
Finally, if $\lambda_{\max} (\tau_x) = \max\{\Tr(\tau_x),\lambda_{\max} (\tau_x), 0\}$, we have $M_{1 \vert x} = \ketbra{\psi_x}$, $M_{2 \vert x} = \id - \ketbra{\psi_x}$ as the optimal measurement, where $\ket{\psi_x} \in \mathbb{C}^2$ is the eigenvector of $\tau_x$ with largest eigenvalue.

\subsection{Bell nonlocality}\label{sec:bell_nonlocality}
We now turn our attention to the methods related to deciding whether a two-qubit state can manifest Bell nonlocality.
With a few exceptions and slight differences, the core ideas behind such methods are in general similar to the ones related to quantum steering, presented in the previous section.
We start in \cref{sec:nonlocality_all_proj} by presenting the methods that aim to construct LHV models for two-qubit states under all projective measurements, or to certify that a certain two-qubit state can manifest Bell nonlocality.
In \cref{sec:nonlocality_finite}, we discuss methods that tackle the problem of understanding how many measurements Alice and Bob need to perform to reveal the nonlocality of a given state.
Finally, in \cref{sec:nonlocality_inequalities}, we present methods to bound the optimal score of a given state for a given Bell inequality.

\subsubsection{Locality under all projective measurements}\label{sec:nonlocality_all_proj}
The methods discussed in this section compute bounds for
\begin{equation}
    \eta_{\mathrm{LHV}}(\rho_{AB}) = \max\{ \eta \in [0,1] ~|~ \eta\rho_{AB} + (1 - \eta) \rho_{\text{noise}} \in \text{LHV}\}.
\end{equation}
The first method we present, proposed in~\cite{Hirsch2016AlgorithmicConstruction, Cavalcanti2016GeneralMethod}, is based on the same idea as the semidefinite programming-based method for steering discussed in~\cref{subsubsec:steering_all_proj}.
For the case of Bell nonlocality, this idea leads to a linear programme, rather than an SDP, and it can be used to compute both lower and upper bounds on $\eta_{\mathrm{LHV}}(\rho_{AB})$.

The scalability of this linear programme, however, is a serious obstruction for obtaining increasingly tighter bounds.
In this sense, different ways of solving the underlying convex optimisation problem have been later used~\cite{Hirsch2017BetterModels, Designolle2023Grothendieck}.
More notably, \textit{Frank-Wolfe} algorithms have been recently applied to tighten the bounds on $\eta_{\text{LHV}}(\rho_{AB})$ for some special classes of states $\rho_{AB}$~\cite{Designolle2023Grothendieck, Designolle2026Grothendieck, Besançon2021FrankWolfe.jl, Pokutta2023FrankWolfeIntro}.
Similarly, the new LHV models constructed in \cref{sec:new_lhv_models} also come from Frank-Wolfe algorithms, with a post-processing step to make the models fully analytical (see~\cite{GitHub} and  Appendices~\ref{app:explicit_bounds} and~\ref{app:grothendieck}).

Although more powerful, the use of Frank-Wolfe algorithms requires some familiarity with the underlying methods, as they do not stand at the same technological level as linear or semidefinite programmes, for example.
For the latter problems, a plethora of reliable solvers are readily available for a relatively naive use.
On the other hand, the libraries that implement Frank-Wolfe algorithms are in a much earlier stage, despite great advances in the last few years~\cite{Besançon2021FrankWolfe.jl}.
Moreover, it is important to notice that for the cases where Frank-Wolfe algorithms become relevant, a single successful run can be computationally demanding, and take several days to converge to a final answer.

A simple and fast approach, which in some cases may avoid the use of long and demanding extra computations, has been proposed in~\cite{Aguilar2024Broadcast}.
The core idea of this method is to attempt to decompose any given input state $\rho_{AB}$ as a convex combination of a state which is previously known to admit an LHV model subjected to a local positive map.
We extend this construction by allowing several reference states with known LHV models in the same instance, with separate positive maps for each.
This gives a fast way to compute lower bounds on $\eta_{\mathrm{LHV}}(\rho_{AB})$.
Although it works for any two-qubit input state $\rho_{AB}$, we observe that it is particularly useful for states which are in some sense close to those that are known to admit an LHV model.

\paragraph{A linear programming formulation based on~\cite{Hirsch2016AlgorithmicConstruction, Cavalcanti2016GeneralMethod}:}
For any set of $m_A$ rank-one projective measurements $\{A_{a \vert x}\}$ acting on $\mathbb{C}^{d_A}$ and $m_B$ rank-one projective measurements $\{B_{b \vert y}\}$ acting on $\mathbb{C}^{d_B}$, the linear programme
\begin{align} \label{eq:nonlocality_LP}
  \eta_{\text{LP}}(\rho_{AB}, \{A_{a \vert x}\}, &\{B_{b \vert y}\}) = \max \; \eta \\
  \text{s.t.} \; &\Tr\left[A_{a \vert x} \otimes B_{b \vert y} \left(\eta \rho_{AB} + (1-\eta) \rho_\text{noise}\right)\right] = \sum_{\lambda = 1}^{d_B^{m_B}} p(\lambda, a \vert x)D(b \vert y, \lambda), \quad \forall a, b, x, y\nonumber\\[-6pt]
  &p(\lambda, a \vert x) \geq 0, \quad \forall \lambda,\qquad 0\leq\eta\leq1,\nonumber\\
  &\sum_{a = 1}^{d_A} p(\lambda, a \vert x) = \sum_{a = 1}^{d_A} p(\lambda, a \vert x'), \quad \forall \lambda, a, x, x',\nonumber
\end{align}
computes an upper bound on $\eta_{\text{LHV}}(\rho_{AB})$, i.e.,
\begin{equation}
    \eta_{\text{LHV}}(\rho_{AB}) \leq \eta_{\text{LP}}(\rho_{AB}, \{A_{a \vert x}\}, \{B_{b \vert y}\}).
\end{equation}
And by using an outer approximation of the set of measurements, we can also use a similar linear programme to compute lower bounds on $\eta_{\text{LHV}}(\rho_{AB})$.
More precisely, if $\{N_{a \vert x}\}$ is a set of $d_A$-dimensional hermitian operators, normalised by $\sum_a N_{a \vert x} = \id$, and such that any rank-one $d_A$-dimensional projective measurement can be written as a convex combination of $\{Q_{a \vert x}\}$, see \cref{eq:measurements_outer}, and if $\{Q_{b \vert y}\}$ is a set of $d_B$-dimensional measurements with similar properties, then
\begin{equation}
    \eta_{\text{LHV}}(\rho_{AB}) \geq \eta_{\text{LP}}(\rho_{AB}, \{N_{a \vert x}\}, \{Q_{b \vert y}\}).
\end{equation}

Similarly to what we discussed in the analogous method for steering, this method can be applied to any input state $\rho_{AB}$ with any desired noise state $\rho_{\text{noise}}$.
However, notice that the computation of lower bounds on $\eta_{\text{LHV}}(\rho_{AB})$ relies on ``quasi-measurements'', which have elements which are not positive semidefinite.
Thus, for bipartite states whose reduced density matrices have a high degree of purity the method might not work well in practice, since negative probabilities may be generated upon applying the quasi-measurements, and a local hidden-variable model can never account for them.

The most significant difficulty in obtaining good bounds with this method is the fact that the size of the linear programme~\eqref{eq:nonlocality_LP} scales exponentially with the number of measurements applied by one of the parties.
Similarly to the SDP given by \cref{eq:steering_SDP}, the origin of this problem is the necessity of listing all the deterministic probability distributions $D(b \vert y, \lambda)$.
The method we discuss in the following aims at circumventing this problem.

\paragraph{The Frank-Wolfe method~\cite{Designolle2023Grothendieck}:} In a few words, the main idea proposed in~\cite{Designolle2023Grothendieck} is to attempt to solve the optimisation problem \cref{eq:nonlocality_LP} via Frank-Wolfe algorithms~\cite{Pokutta2023FrankWolfeIntro}.
Importantly, to do so one is not required to list all the deterministic probability functions $D(b \vert y, \lambda)$ at once, thus avoiding the exponential scaling of the problem's size.
Instead, loosely speaking, Frank-Wolfe algorithms attempt to iteratively and dynamically choose a few useful strategies $D(b \vert y, \lambda)$ in such a way as to construct an LHV model that is as close as possible to the target correlation.
For the construction of analytical LHV models, a further step, independent of the algorithm itself, is necessary to close the gap between the target correlation and the model constructed by the algorithm~\cite{Hirsch2017BetterModels, Designolle2023Grothendieck}.
For a more detailed exposition on Frank-Wolfe algorithms we refer the reader to~\cite{Pokutta2023FrankWolfeIntro}, while the reader interested in their application for the construction of LHV models is invited to consult~\cite{Designolle2023Grothendieck}.
For the LHV models we constructed in \cref{sec:new_lhv_models}, an extension of the results that allow for the construction of analytical models was required, and this extension is discussed in \cref{app:explicit_bounds}.

The Frank-Wolfe method implemented in \texttt{Capibara.jl} uses the implementation of the package \texttt{BellPolytopes.jl}~\cite{Designolle2023Grothendieck}, and our modifications are mostly targeted at making the method easier to use.
In this sense, we should highlight a few important aspects of the method for the user with not much experience with Frank-Wolfe algorithms.
First, while the method is able to produce upper bounds on $\eta_{\text{LHV}}(\rho_{AB})$, these are \textit{heuristic} and thus not directly certified.
For their certification, one should take the Bell inequality produced by the algorithm, compute its local bound and verify that the target behaviour violates it.
It turns out, however, that the methods to compute local bounds to inequalities are often the bottleneck in this procedure~\cite{Designolle2023Grothendieck, Designolle2026Grothendieck}.

For this reason, the Frank-Wolfe method is more powerful and reliable to compute lower bounds on $\eta_{\text{LHV}}(\rho_{AB})$.
Still, since its core idea is to navigate within the local polytope, attempting to get as close as possible to the target correlation, it is good practice to check to which precision the final model obtained by the algorithm matches the target behaviour.
While achieving a precision similar to that of linear or semidefinite programme solvers may be challenging and demanding, a useful alternative is to post-process the result of Frank-Wolfe algorithms using techniques to make the model analytical, at the cost of some extra noise.
This is what is done both in~\cite{Hirsch2017BetterModels, Designolle2023Grothendieck} and in \cref{sec:new_lhv_models}, although the techniques used here are slightly more general (see \cref{app:explicit_bounds}).

Overall, a good use of the Frank-Wolfe method requires, in general, a fine balance between the available computational resources and the convergence criteria.
In this sense, while the method implemented in \texttt{Capibara.jl} can serve as a quick first test, we recommend more advanced users interested in obtaining more precise and rigorous bounds, to directly call the functions in \texttt{BellPolytopes.jl}.
Although more complicated to use, these functions allow the user to choose more parameters and tailor Frank-Wolfe algorithms towards their specific goals.

\paragraph{A semidefinite programming formulation based on the positive-maps method of~\cite{Aguilar2024Broadcast}:}
A simple and efficient approach that in some cases avoids a computationally demanding run of one of the methods above has been proposed in~\cite{Aguilar2024Broadcast}.
The resulting method leads to a semidefinite programme that computes lower bounds on $\eta_{\text{LHV}}(\rho_{AB})$ for two-qubit states $\rho_{AB}$.
Its core idea is to notice that if we have a set of states $\{\rho_i\}_{i=1}^N$ which are known to admit an LHV model, any other state  $\rho_{AB}$ that can be written as
\begin{equation}\label{eq:decomp_pos_maps}
  \rho_{AB}= \pi(0)\rho_\text{sep} + \sum_{i=1}^N \pi(i) \, \Lambda_i\otimes \id_2(\rho_i),
\end{equation}
where $\rho_\text{sep}$ is a separable state, $\Lambda_i$ are positive (but not necessarily completely positive) trace-preserving linear maps, and $\{\pi(i)\}_{i=0}^{N}$ is a probability distribution, also admits an LHV model.

When dealing with two-qubit states, separability is completely characterised by the PPT criterion, and positive maps are linear combinations of completely positive and completely co-positive maps (i.e., completely positive maps composed with transposition).
Therefore, if we are given the set of states $\{\rho_i\}$, testing whether a decomposition as \cref{eq:decomp_pos_maps} exists for a given input state $\rho_{AB}$ can be cast as an SDP:\footnote{Strictly speaking, both $\pi(i)$ and $\Lambda_i$ are variables, so their product makes the first constraint nonlinear.
A standard SDP trick is to absorb the weights into new variables $S=\pi(0)\rho_{\mathrm{sep}}$ and $\Phi_i=\pi(i)\Lambda_i$.
With $\tr S=\pi(0)$ and $\Phi_i^\dagger(\id)=\pi(i)\id$, the constraints are then affine.}
\begin{align}\label{eq:nonlocality_SDP}
  \eta_{\text{SDP}}(\rho_{AB}, \{\rho_i\}) = &\max \; \eta \\
  \text{s.t.}& \eta \rho_{AB} + (1-\eta) \rho_\text{noise} = \pi(0)\rho_\text{sep} + \sum_{i=1}^N \pi(i) \, \Lambda_i\otimes \id_2(\rho_i),\nonumber\\
  &\rho_{\text{sep}}\geq0, \quad \tr(\rho_\text{sep})=1, \quad \rho_{\text{sep}}^{T_A}\geq0\nonumber\\
  & \sum_{i=0}^N\pi(i)=1,  \quad \pi(i)\geq0, \quad \forall i,\qquad 0\leq\eta\leq1 \nonumber\\
  & \Lambda_i \in \{\text{Positive} + \text{Trace-Preserving}\},\; \quad \forall i.\nonumber
\end{align}
It follows that
\begin{equation}
    \eta_{\text{LHV}}(\rho_{AB}) \geq \eta_{\text{SDP}}(\rho_{AB}, \{\rho_i\}).
\end{equation}

This idea was first used in~\cite{Aguilar2024Broadcast} to construct a local model for an experimental state which is close to the two-qubit Werner state with visibility $\eta \approx 0.6875$.
This value was the best lower bound on the nonlocality visibility of the Werner states known at the time, and it had been computed via a run of the Frank-Wolfe method that took over one month of computational time~\cite{Designolle2023Grothendieck}.
On the other hand, using the Werner state with such a visibility in \cref{eq:nonlocality_SDP} to construct an LHV model for the experimental state of~\cite{Aguilar2024Broadcast} is an SDP that can be run in less than a second.

Moreover, notice that there are many possible modifications to the SDP~\eqref{eq:nonlocality_SDP}.
For example, one could add extra terms in its first constraint with states $\rho_i$ appearing with a positive map applied on Bob's side, rather than on Alice's.
Or, instead of only asking for the separability of $\rho_\text{sep}$, one could ask that it admits an LHV model, according to the linear programming-based method discussed earlier (see~\cite{Fillettaz2018AlgorithmicConstruction}).

In practice, however, we observe that this method is particularly useful for finding LHV models for states $\rho_{AB}$ which are in some sense close to those in the set $\{\rho_i\}$.
Keeping this application in mind, and with the additional goal of maintaining a fast method with low computational cost, the version currently implemented in \texttt{Capibara.jl} is precisely given by \cref{eq:nonlocality_SDP} with the extra terms in its first constraint containing the states $\{\rho_i\}$ with positive maps applied on Bob.

\subsubsection{Locality under finite measurements}\label{sec:nonlocality_finite}
Similarly to \cref{subsubsec:steering_finite}, in this section we discuss a method that aims at understanding how many measurements Alice and Bob need to apply so that a given state $\rho_{AB}$ demonstrates Bell nonlocality.
That is, this method computes lower and upper bounds for
\begin{equation}
    \eta_{\text{LHV}_n}(\rho_{AB}) = \max\{ \eta \in [0,1] ~|~ \eta\rho_{AB} + (1 - \eta) \rho_{\text{noise}} \in \text{LHV}_n\}, 
\end{equation}
where the notation $\rho \in \text{LHV}_n$ is used to denote that if Alice and Bob each perform $n$ measurements on the bipartite state $\rho$, the resulting correlation does not demonstrate Bell nonlocality.

For any given state $\rho_{AB}$, an upper bound on $\eta_{\text{LHV}_n}(\rho_{AB})$ can be computed by choosing sets of $n$ measurements $\{A_{a \vert x}\}_{x = 1}^n$ and $\{B_{b \vert y}\}_{y = 1}^n$ and computing the linear programme \cref{eq:nonlocality_LP}.
That is,
\begin{equation}
    \eta_{\text{LHV}_n}(\rho_{AB}) \leq \eta_{\text{LP}}\left(\rho_{AB}, \{A_{a \vert x}\}_{x = 1}^n, \{B_{b \vert y}\}_{y = 1}^n\right).
\end{equation}
Similarly to the method discussed in \cref{subsubsec:steering_finite} based on~\cite{bavaresco17}, a lower bound on $\eta_{\text{LHV}_n}(\rho_{AB})$ can be computed by choosing finite outer approximations (in the same sense as considered in the previous section) of the sets of measurements $\{N_{a \vert x}\}$, $\{Q_{b \vert y}\}$, where $x \in \{1, \ldots, m_x\}$, $y \in \{1, \ldots\, m_y\}$, with $m_x, m_y \geq n$, and by noticing that
\begin{equation}
    \eta_{\mathrm{LHV}_n}(\rho_{AB}) \geq \min_{\substack{X, Y \subseteq \{1, \ldots, m\}\\
    \vert X \vert = \vert Y \vert = n}}\eta_{\text{LP}}(\rho_{AB}, \{N_{a \vert x}\}_{x \in X}, \{Q_{b \vert y}\}_{y \in Y}).
\end{equation}

\subsubsection{Bell inequalities}\label{sec:nonlocality_inequalities}
Bell inequalities are often the most convenient way to certify that a state can manifest Bell nonlocality.
A Bell inequality is an expression of the form
\begin{equation}
    \sum_{a, b, x, y} G_{a, b, x, y}p(ab \vert xy) \leq \beta,
\end{equation}
satisfied by all correlations $p(ab \vert xy)$ that admit a local hidden-variable model.
Thus, if one finds measurements $\{A_{a \vert x}\}$ and $\{B_{b \vert y}\}$ for which $\sum_{a, b, x, y} G_{a, b, x, y}\Tr\left(A_{a \vert x} \otimes B_{b \vert y} \rho_{AB}\right) > \beta$, this implies that $\rho_{AB}$ can demonstrate Bell nonlocality.

In this sense, in this section we discuss methods to bound the maximum score that a given state $\rho_{AB}$ can achieve in a Bell expression with given coefficients $G_{a, b, x, y}$.\footnote{Complementarily, the package \texttt{Ket.jl} implements a method to compute the local bound of a given inequality~\cite{Araujo2025Ket}.}
More precisely, given $\rho_{AB}$ and $G_{a, b, x, y}$, our goal is to compute
\begin{equation}\label{eq:inequality_score}
    \max_{\{A_{a \vert x}\}, \{B_{b \vert y}\}} \sum_{a, b, x, y} G_{a, b, x, y} \Tr\left(A_{a \vert x} \otimes B_{b \vert y} \rho_{AB}\right).
\end{equation}
Although in some particular cases this problem admits a simple solution (e.g., in the case of the CHSH inequality for two qubits~\cite{Horodecki1995CHSHCriterion}), no comparably simple method is known in general.
The corresponding problem for steering inequalities can be solved with a single SDP (see \cref{subsubsec:steering_inequaities}).
The methods we present in this section compute lower and upper bounds on such a maximum score.
For generic states and inequalities, these methods lead to semidefinite programmes, but for the specific case of two-qubit states under dichotomic measurements, the underlying optimisation problems can be solved by the computation of matrix eigenvalues.

On the one hand, the method we present to compute a lower bound on \cref{eq:inequality_score} is a straightforward application of an alternating optimisation procedure commonly known as \textit{seesaw} and widely used in the community~\cite{Pal2010I3322, Tavakoli2024ReviewSDP}.
On the other hand, based on the ideas proposed in~\cite{bavaresco17}, we present a general method to upper bound the score using an outer approximation of Alice's measurements.
We notice that an alternative method to do so, based on a hierarchy of SDPs, has been proposed in~\cite{Liang2007BellBounds}.
The latter method is not implemented in \texttt{Capibara.jl} and is thus not discussed in this section.

Both of the methods presented in this section are based on the fact that if the measurements performed by one of the parties are fixed, then we can easily determine the optimal measurements for the other party.
That is, suppose that the measurements $\{B_{b \vert y}\}$ are fixed and we would like to solve
\begin{equation}\label{eq:inequality_score_A_fixed}
    \max_{\{A_{a \vert x}\}} \sum_{a, b, x, y} G_{a, b, x, y} \Tr\left(A_{a \vert x} \otimes B_{b \vert y} \rho_{AB}\right),
\end{equation}
for a given state $\rho_{AB}$ and inequality expression $G_{a, b, x, y}$.
Noticing that
\begin{equation}
    \max_{\{A_{a \vert x}\}} \sum_{a, b, x, y} G_{a, b, x, y} \Tr\left(A_{a \vert x} \otimes B_{b \vert y}~\rho_{AB}\right) = \max_{\{A_{a \vert x}\}}\sum_{a, x} \Tr(A_{a \vert x} \otimes W_{a \vert x}~\rho_{AB}),
\end{equation}
where $W_{a \vert x} = \sum_{b, y} G_{a, b, x, y} B_{b \vert y}$, we recognise exactly the problem discussed in \cref{subsubsec:steering_inequaities}.
Thus, in the most general case this can be solved by a single SDP~\cite{quintino14, Liang2007BellBounds}.
Moreover, in our case of interest, namely, two-qubit states under dichotomic measurements, the problem can be solved in a simpler way by using \cref{eq:inequality_score_with_eigvals}, which only relies on the computation of matrix eigenvalues~\cite{Pal2010I3322, Werner2001BellIneqs&Ent}.

Therefore, a simple procedure to determine a lower bound on \cref{eq:inequality_score} is to alternate between optimising over Alice's and Bob's measurements.
That is, start by fixing some (possibly random) measurements $\{B_{b \vert y}\}$ for Bob, and optimise over Alice's measurements as just discussed.
Then, fixing the measurements obtained for Alice with this optimisation, now optimise over Bob's measurements using the same method, and repeat until convergence.
Although this procedure is not guaranteed to converge to the optimal solution of \cref{eq:inequality_score}, it is a simple way to obtain increasingly better lower bounds on it.

Now, to compute an upper bound on \cref{eq:inequality_score}, let us assume that the inequality $G_{a, b, x, y}$ is defined in a scenario where $x \in \{1, \ldots, m_x\}$.
Then, consider an outer approximation of the set of measurements $\{N_{a \vert x}\}$ containing $n \geq m_x$ quasi-measurements, in a similar style as those considered in the previous sections.
Additionally, assume that the deterministic measurements $\{\id, 0\}$ and $\{0,\id\}$ are included in the set $\{N_{a \vert x}\}$.
Then, it holds that
\begin{equation}
    \max_{\{A_{a \vert x}\}, \{B_{b \vert y}\}} \sum_{a, b, x, y} G_{a, b, x, y} \Tr\left(A_{a \vert x} \otimes B_{b \vert y} \rho_{AB}\right) \leq \max_{f: m_x \rightarrow n} \max_{\{B_{b \vert y}\}}\sum_{a, b, x, y} G_{a, b, x, y} \Tr\left(N_{a \vert f(x)} \otimes B_{b \vert y} \rho_{AB}\right).
\end{equation}
The right-hand side of the equation above can be computed by listing all the functions $f: m_x \rightarrow n$ and solving the optimisation problem over Bob's measurements as discussed before.

Interestingly, in some simple cases this method can also serve as an alternative to the methods discussed in \cref{sec:nonlocality_finite}.
In the scenarios where Alice and Bob each perform 2, 3 or 4 dichotomic measurements, all the facet inequalities of the local polytope are known~\cite{fine82, collins04, Deza2016CompleteListIneqs4422, Oudot2019CompleteListIneqs4422, Cruzeiro2019CompleteListIneqs4422}.
Thus, to prove that a state does not demonstrate nonlocality in those scenarios, it suffices to use the methods above to prove that it cannot violate any of the corresponding facet Bell inequalities.

\section{Discussion}
In contrast with entanglement, deciding whether any given two-qubit state can exhibit steering or nonlocality is a considerably difficult problem, and the best available tools to do so are computational methods.
In this work, we bring together and refine such computational methods in a user-friendly \texttt{Julia} package, \texttt{Capibara.jl}.
As applications, we estimate the relative volumes of two-qubit states, with respect to the Hilbert-Schmidt metric, that are able to demonstrate steering and nonlocality, and construct local models for families of partially entangled states.
In particular, we obtain a local hidden-variable model for all projective measurements on the two-qubit Werner state with visibility $\eta \approx 0.69106$, improving on the earlier model at $\eta \approx 0.6875$~\cite{Designolle2023Grothendieck}.
This additionally yields an upper bound on the Grothendieck constant of order three: $K_G(3) < 1.44705$.

One interesting point illustrated by our results is the difference in how accurately current methods can characterise steering and Bell nonlocality.
While for steering we obtain relatively tight bounds in decent computational runtimes, the gaps between nonlocality bounds leave open intriguing questions.
For example, for steering we easily observe how performing more measurements can be useful for demonstrating the steerability of a given state, but for nonlocality every state for which we found a Bell violation in our random sample also violated CHSH.
It would be interesting to better understand the power of the CHSH inequality to detect the nonlocality of two-qubit states, and to investigate whether better methods for doing so exist.

A further question is whether general POVMs can reveal steering or Bell nonlocality in a two-qubit state that admits the corresponding LHS or LHV model for all projective measurements.
For two-qubit Werner states~\cite{Zhang2024WernerPOVM, Renner2024WernerPOVM} and, more generally, for two-qubit states with maximally mixed marginals~\cite{Zhang2026IncompatibilityPOVM}, the existence of an LHS model for all projective measurements implies the existence of one for all POVMs.
Whether this implication holds for arbitrary two-qubit states remains open.
For the case of Bell nonlocality, even for two-qubit Werner states, it is unknown whether non-projective POVMs can reveal nonlocality at a visibility for which an LHV model exists for all projective measurements~\cite{Zhang2024WernerPOVM}.
We hope \texttt{Capibara.jl} can help address these questions by identifying states with a certified LHS or LHV model for all projective measurements.
Then, for such states, a violation of a steering or Bell inequality using three- or four-outcome POVMs would rule out the corresponding model for all POVMs.
Developing simple and efficient methods for constructing LHS and LHV models for general POVMs is a natural direction for future work.

\section*{AI disclosure}
ChatGPT-6 Astra was used for revising, checking and optimising the code in the package \texttt{Capibara.jl}, as well as the code used to produce the examples discussed in \cref{sec:contributions}.
The model was further used to assist with the text, figures and plots.
The authors take full responsibility for the code and the results here discussed.

\section*{Acknowledgements}
We thank Jessica Bavaresco for creating the \texttt{Capibara.jl} logo.
This work was funded by QuantEdu France, a State aid managed by the French National Research Agency for France 2030 with the reference ANR-22-CMAS-0001, the JCJC programme under grant number ANR-25-CE47-6396-01-HOQO-KS, and the Quantum Information Center Sorbonne through the Investissements d'Excellence programme (Idex) of the Sorbonne University Alliance.
S.D.~thanks the Zuse Institute Berlin, where most of the computations for the upper bounds on finite-order Grothendieck constants were run in 2024.

\appendix
\addtocontents{toc}{\protect\setcounter{tocdepth}{0}}

\newpage
\section{Explicit bounds on visibilities of partially entangled states}\label{app:explicit_bounds}
For the results exhibited in \cref{fig:visibilitiesMandMM} of \cref{sec:new_lhv_models}, we split the interval $[0,\pi/4]$ into 12 equal parts, setting $\theta_i\coloneqq i \pi/48 $ for $i\in\{0,1,\ldots,12\}$, and bound the critical visibilities for steering and Bell nonlocality of the states in \cref{eq:MM_states,eq:mafalda_states} for all projective measurements.
For deciding the critical visibility of steering, we use a symmetrised version of the critical radius method~\cite{Nguyen2019LHSCriterion}, using a polytope which is distributed in the Bloch sphere as 29 latitudinal circles, each with 80 equally distributed points, and the two poles.
For constructing LHV models, we use the Frank-Wolfe method proposed in~\cite{Designolle2023Grothendieck}, with measurements from~\cite{Hirsch2017BetterModels} (except in the case $\theta_i = \pi/4$, see below).
More precisely, these measurements are obtained by rotating regular $n$-gons around the $z$ axis with an angle $2\pi/n$, leading to $n^2$ pairs of antipodal points when $n$ is odd.
These choices of polytope and measurements are well suited to the states considered, since they have a restricted $U\otimes U^*$ symmetry, specifically, only when $U$ is a rotation around the $z$ axis.
For both methods, this symmetry allows us to significantly accelerate computations~\cite{Nguyen2019LHSCriterion, Designolle2024Symmetric}.

Note that the number of measurements we used to construct LHV models for the states in \cref{eq:MM_states,eq:mafalda_states} is not the same.
The reason for this difference is that the states in \cref{eq:MM_states} enjoy a higher degree of symmetry, namely, they are invariant under permutation of Alice and Bob.
This reduces accordingly the dimension of the space in which the optimisation is performed.
While for the states in \cref{eq:mafalda_states} we use a set of 625 measurements for Alice and Bob (corresponding to $n = 25$ in the recipe described in the paragraph above), for the states \cref{eq:MM_states} we are able to use a set of 961 measurements (which corresponds to $n =31$ in the above recipe).
Additionally, it happens that for $\theta_1$ and $\theta_2$, the behaviours obtained with the associated ``quasi-measurements'' (see \cref{sec:nonlocality_all_proj}) contain negative entries at the expected nonlocality threshold, and this prevents the method from generating useful lower bounds (see the discussions in \cref{subsubsec:steering_all_proj,sec:nonlocality_all_proj}).

The set of measurements we used to construct an LHV model for the states with $\theta_i = \pi/4$ is also different.
In this case, notice that \cref{eq:MM_states,eq:mafalda_states} define the same state, which is equivalent to the Werner state in \cref{eq:werner_states} under local unitaries.
As mentioned in the main text, the critical visibility of nonlocality of the Werner state is related to the so-called Grothendieck constant of order three $K_G(3)$, and there has been a significant effort in the literature to compute increasingly better bounds on it.
We leave the details of our results in that regard to \cref{app:grothendieck}.

To compute upper bounds on the critical visibilities of nonlocality, we used a set of $31$ measurements obtained by adding the (renormalized) centres of the facets and edges of a regular dodecahedron.
The bottleneck that limits such a number of measurements is the fact that the upper bound coming from the Frank-Wolfe algorithm needs to be certified by a violation of a Bell inequality, and the methods to compute the local bounds of such inequalities can only go so far.

The LHS bounds displayed in \cref{tab:partially_ent_states} can be straightforwardly verified using the methods of \texttt{Capibara.jl}, since the symmetrised version of the critical radius method~\cite{Nguyen2019LHSCriterion} and the polytope we used are implemented in the package.
The code used to produce the Frank-Wolfe results in \cref{tab:partially_ent_states} can be found in~\cite{GitHub} together with the numerical data.
Moreover, for the lower bounds on the nonlocality visibilities, it is important to note that the last step used in~\cite{Designolle2023Grothendieck} to make the final visibility analytical relies on the proof that a certain sphere is contained in the local polytope; here, since we consider a different noise model for the states \cref{eq:mafalda_states}, these arguments have to be adapted.
We refer to the documentation of the related functions in the file \texttt{M\_25/radius.jl} in~\cite{GitHub} for the computation of the $\theta$-dependent radius.

\begin{table}[h!]
  \centering
  \begin{tabular}{|c|c|c|c|c|c|c|}
    \hline
    \multicolumn{2}{|c|}{State} & LHS$_{A\rightarrow B}^\text{low}$ & LHS$_{A\rightarrow B}^\text{up}$ & LHV$^\text{low}$ & LHV$_{31}^\text{up}$ & CHSH \\\hline
                                                                          & $\theta_0$    & 1        & 1        & 1      & 1      & 1      \\\cline{2-7}
                                                                          & $\theta_1$    & 0.9462   & 0.9470   & -      & 0.9927 & 0.9916 \\\cline{2-7}
                                                                          & $\theta_2$    & 0.8621   & 0.8632   & -      & 0.9772 & 0.9681 \\\cline{2-7}
                                                                          & $\theta_3$    & 0.7812   & 0.7824   & 0.9281 & 0.9458 & 0.9339 \\\cline{2-7}
                                                                          & $\theta_4$    & 0.7116   & 0.7129   & 0.8893 & 0.8961 & 0.8944 \\\cline{2-7}
                                                                          & $\theta_5$    & 0.6545   & 0.6558   & 0.8485 & 0.8545 & 0.8542 \\\cline{2-7}
                                                                          & $\theta_6$    & 0.6087   & 0.6100   & 0.8117 & 0.8200 & 0.8165 \\\cline{2-7}
                                                                          & $\theta_7$    & 0.5727   & 0.5758   & 0.7779 & 0.7920 & 0.7834 \\\cline{2-7}
                                                                          & $\theta_8$    & 0.5451   & 0.5463   & 0.7471 & 0.7661 & 0.7559 \\\cline{2-7}
                                                                          & $\theta_9$    & 0.5247   & 0.5259   & 0.7212 & 0.7396 & 0.7345 \\\cline{2-7}
                                                                          & $\theta_{10}$ & 0.5107   & 0.5119   & 0.7023 & 0.7249 & 0.7193 \\\cline{2-7}
                                                                          & $\theta_{11}$ & 0.5026   & 0.5038   & 0.6913 & 0.7106 & 0.7101 \\\cline{2-7}
    \parbox[t]{3mm}{\multirow{-13}{*}{\rotatebox[origin=c]{90}{Global depolarising}}} & $\theta_{12}$ & 0.5      & 0.5      & 0.6910 & 0.7066 & 0.7071 \\\hline
                                                                          & $\theta_0$    & 1        & 1        & 1      & 1      & 1      \\\cline{2-7}
                                                                          & $\theta_1$    & 0.9096   & 0.9163   & -      & 0.9928 & 0.9916 \\\cline{2-7}
                                                                          & $\theta_2$    & 0.8295   & 0.8327   & -      & 0.9772 & 0.9681 \\\cline{2-7}
                                                                          & $\theta_3$    & 0.7591   & 0.7613   & 0.8900 & 0.9322 & 0.9339 \\\cline{2-7}
                                                                          & $\theta_4$    & 0.6989   & 0.7007   & 0.8616 & 0.8961 & 0.8944 \\\cline{2-7}
                                                                          & $\theta_5$    & 0.6479   & 0.6494   & 0.8204 & 0.8545 & 0.8542 \\\cline{2-7}
                                                                          & $\theta_6$    & 0.6055   & 0.6069   & 0.7940 & 0.8193 & 0.8165 \\\cline{2-7}
                                                                          & $\theta_7$    & 0.5713   & 0.5726   & 0.7674 & 0.7884 & 0.7834 \\\cline{2-7}
                                                                          & $\theta_8$    & 0.5445   & 0.5458   & 0.7407 & 0.7621 & 0.7559 \\\cline{2-7}
                                                                          & $\theta_9$    & 0.5245   & 0.5258   & 0.7180 & 0.7368 & 0.7345 \\\cline{2-7}
                                                                          & $\theta_{10}$ & 0.5107   & 0.5119   & 0.7002 & 0.7208 & 0.7193 \\\cline{2-7}
                                                                          & $\theta_{11}$ & 0.5026   & 0.5037   & 0.6902 & 0.7102 & 0.7101 \\\cline{2-7}
    \parbox[t]{3mm}{\multirow{-13}{*}{\rotatebox[origin=c]{90}{Local depolarising}}}      & $\theta_{12}$ & 0.5      & 0.5      & 0.6910 & 0.7066 & 0.7071 \\\hline
  \end{tabular}
  \caption{
    Bounds on the critical visibilities of steering and nonlocality for pure partially entangled states subjected to global depolarising noise \cref{eq:MM_states} and local depolarising noise on Bob \cref{eq:mafalda_states} under all projective measurements.
    Details on the methods and parameters used can be found in \cref{app:explicit_bounds}.
    At $\theta_{12}=\pi/4$, the $\mathrm{LHV}^{\mathrm{low}}$ entry for both families is the Werner bound from \cref{app:grothendieck}, rounded down to $0.6910$.
    For comparison, an earlier local model obtained via similar methods reached visibility $0.6875$~\cite{Designolle2023Grothendieck}.
    A Bell inequality gives an upper bound of approximately $0.692356$ on the critical Werner visibility~\cite{Pokutta2026FiniteOrder}.
  }
  \label{tab:partially_ent_states}
\end{table}

\section{Explicit upper bounds on some finite-order Grothendieck constants}\label{app:grothendieck}

In this section we give some details on the method used to obtain the following bounds
\begin{align}
    K_G(3)&\leq\resizebox{0.5\linewidth}{!}{$\KGThreeBound$}\approx1.4470460293476795,\\
    K_G(4)&\leq\resizebox{0.5\linewidth}{!}{$\KGFourBound$}\approx1.5340057734842624.
\end{align}
The common method used to derive these bounds is the following.
Let $p$ be the Gram matrix of the measurement directions chosen initially and $x$ an exact convex combination of local deterministic correlators returned at the end of the computation.
Since the Frobenius unit ball of full correlators is local, a bound $\|v_0p-x\|_{\mathrm F}\leq\epsilon$ certifies $v_0p/(1+\epsilon)$ as local~\cite{Designolle2023Grothendieck}.
A shrinking factor of at least $\eta$ on each side then gives $K_G(d)\leq(1+\epsilon)/(v_0\eta^2)$~\cite{Designolle2026Grothendieck}.

\begin{figure}
    \centering
    \subfloat[\texttt{SI}]{\includegraphics[width=0.33\columnwidth]{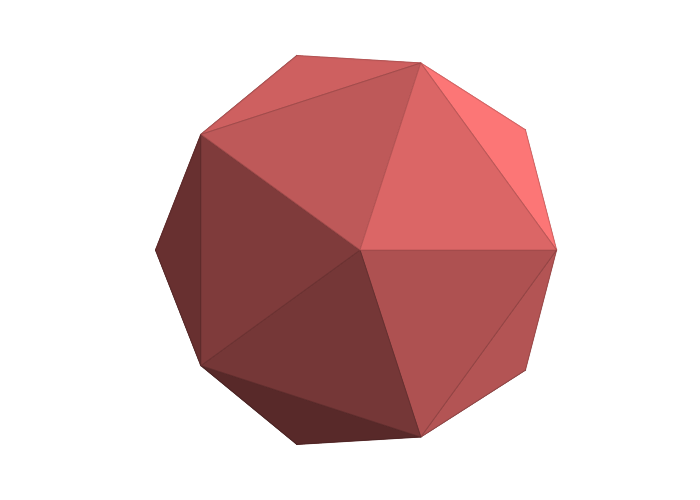}}
    \subfloat[\texttt{SfSI}]{\includegraphics[width=0.33\columnwidth]{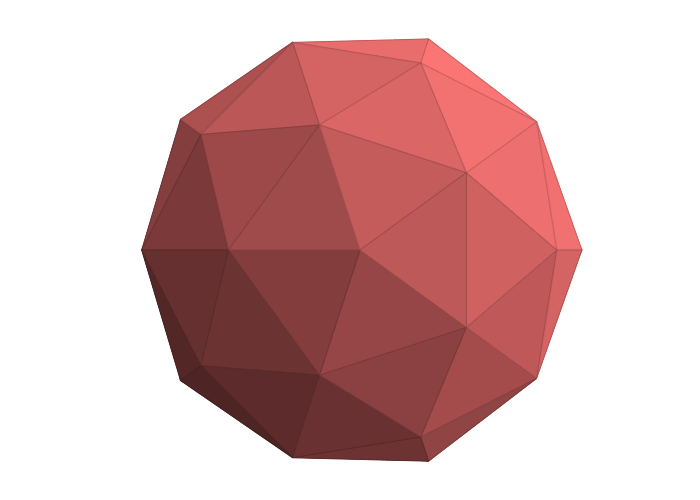}}
    \subfloat[\texttt{SfSfSI}]{\includegraphics[width=0.33\columnwidth]{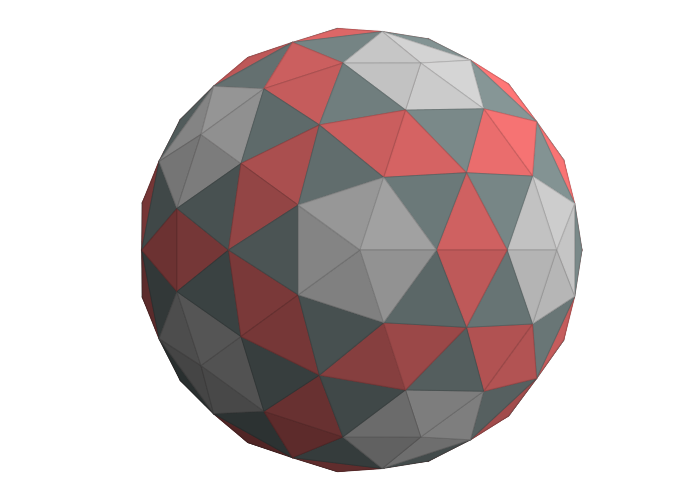}}\\[10pt]
    \subfloat[\texttt{SfSfSfSI}]{\includegraphics[width=0.33\columnwidth]{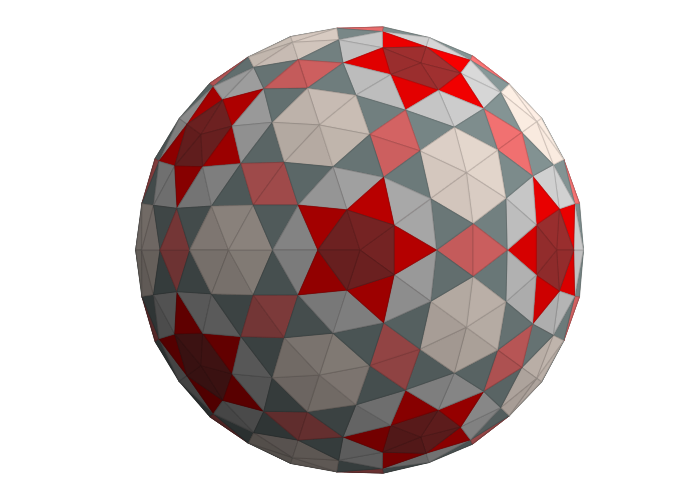}}
    \subfloat[\texttt{SuSfSfSfSI}]{\includegraphics[width=0.33\columnwidth]{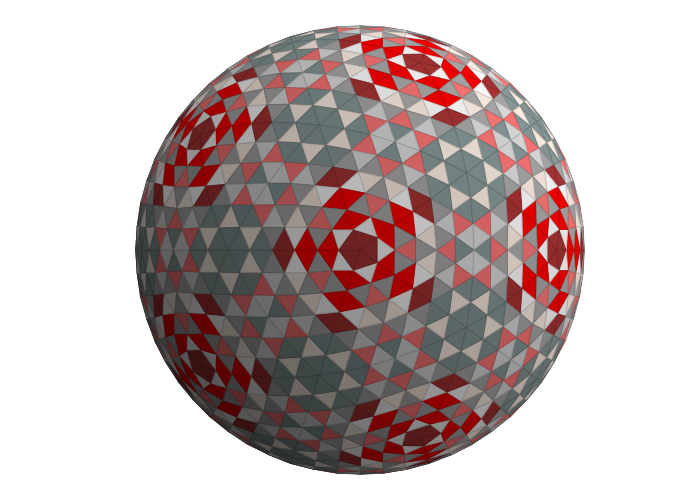}}
    \subfloat[\texttt{SuSuSfSfSfSI}]{\includegraphics[width=0.33\columnwidth]{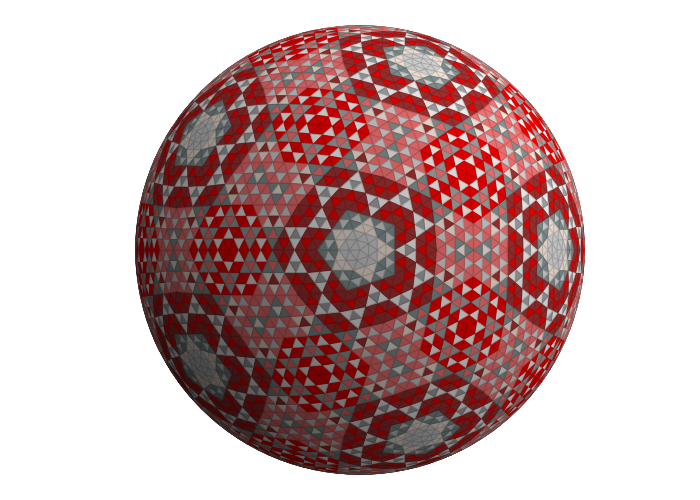}}
    \caption{
        Sequence of polyhedra leading to our polyhedron with 2161 pairs of antipodal vertices used to approximate the sphere with a shrinking factor of approximately $0.999401$.
        The steps (a)-(b), (b)-(c), and (c)-(d) are achieved by adjoining the centres of all faces and projecting them onto the sphere by renormalisation.
        The steps (d)-(e) and (e)-(f) add instead the midpoints of all edges.
        See \cref{tab:polyhedra} for the numbers of vertices and shrinking factors.
        Colours are only added for aesthetic reasons.
    }
    \label{fig:Ic3g2g2}
\end{figure}

In dimension three, the polyhedron used has H3 (icosahedral) symmetry and can be obtained from the icosahedron by adding three times the (normalised) centres of the facets, then twice the (normalised) midpoints of the edges.
The sequence of polyhedra explored along the way can be found in \cref{fig:Ic3g2g2}.
The choice of using the midpoints instead of the centres for the last two iterations is a compromise enforced by the speed of the Frank-Wolfe run, which heavily depends on the dimension of the full and symmetrised subspaces.
After a few months of computation, we obtained 32568 atoms given in \texttt{KG3/Ic3g2g2\_final.dat} of~\cite{GitHub} and reproducing the Gram matrix of this polyhedron with visibility $v_0=0.6919$ up to a numerical error of $8\times10^{-6}$.

In dimension four, the polyhedron used has H4 symmetry and can be obtained from the 600-cell by adding three times the (normalised) centres of the facets.
Some information about the sequence of polyhedra explored along the way can be found in \cref{tab:polyhedra}.
After a few weeks of computation, we obtained 2609 atoms given in \texttt{KG4/Jc3\_final.dat} of~\cite{GitHub} and reproducing the Gram matrix of this polyhedron with visibility $v_0=0.6586$ up to a numerical error of $3\times10^{-6}$.

\begin{table}[h]
    \centering
    \begin{tabular}{|c|c|c|c|r|}
        \hline
        \multirow{2}{*}{$d$} & \multirow{2}{*}{$m$} & \multirow{2}{*}{$\eta$} & Reduced & \multicolumn{1}{c|}{\multirow{2}{*}{Recipe}} \\
        & & & ~dimension~ & \\\hline
        \multirow{9}{*}{3}
            & 6        & 0.794654     & 4          & \texttt{SI}             \\
            & 16       & 0.922602     & 14         & \texttt{SfSI}           \\
            & 46       & 0.971525     & 58         & \texttt{SfSfSI}         \\
            & 136      & 0.990537     & 382        & \texttt{SfSfSfSI}       \\
            & 406      & 0.996786     & 2938       & \texttt{SfSfSfSfSI}     \\
            & 541      & 0.997609     & 5168       & \texttt{SuSfSfSfSI}     \\
            & 1216     & 0.998936     & 25294      & \texttt{SfSfSfSfSfSI}   \\
            & \cc 2161 & \cc 0.999401 & \cc 78986  & \texttt{SuSuSfSfSfSI}   \\
            & 3646     & 0.999643     & 223258     & \texttt{SfSfSfSfSfSfSI} \\\hline
        \multirow{4}{*}{4}
            & 60       & 0.925615     & 9          & 600-cell                \\
            & 360      & 0.970749     & 60         & 120-cell+600-cell       \\
            & 1080     & 0.986625     & 318        &                         \\
            & \cc 7080 & \cc 0.994893 & \cc 8288   &                         \\
        \hline
    \end{tabular}
    \caption{
        Various polyhedra with $m$ pairs of antipodal vertices and their shrinking factor $\eta$, rounded to six decimal places.
        The recipe refers to an adaptation of the website \href{https://github.com/sebastiendesignolle/polyhedronisme}{polyHédronisme}.
        Grey cells identify the cases used to derive our upper bounds on $K_G(3)$ and $K_G(4)$.
    }
    \label{tab:polyhedra}
\end{table}

\end{document}